\documentclass[11pt]{article}
\usepackage[a4paper,margin=1in]{geometry}
\usepackage{graphicx}
\usepackage{amsmath}

\usepackage[numbers,sort&compress]{natbib}
\usepackage{authblk}
\usepackage{siunitx}
\usepackage{hyperref}

\hypersetup{
  colorlinks = true,   
  linkcolor  = blue,    
  citecolor  = blue,  
  urlcolor   = cyan    
}

\begin{document}

\title{Neglecting mesoscale emission plumes underestimates aerosol-cloud-climate cooling}

\author{
    Benjamin~Hernandez$^{1}$,
    Johanna~Mayer$^{2\dagger}$,
    Franziska~Glassmeier$^{3}$\and

    \small$^{1}$Department of Geosciences and Remote Sensing, TU Delft, Delft, Netherlands.\and

    \small$^{2}$European Space Agency, ESRIN, Frascati, Italy.\and

    \small$^{3}$Max Planck Institute for Meteorology, Hamburg, Germany.\and

    \small$^\dagger$Currently at: Max Planck Institute for Meteorology, Hamburg, Germany.
}

\maketitle

\begin{abstract} 
Stratocumulus are a major source of uncertainty for recent and future trends in aerosol-cloud-climate cooling because anthropogenic aerosols can modulate non-linear transitions in their radiative properties. Using a physics-informed, multiscale dynamical system that generalizes detailed simulation data, we show that such transitions are notably more sensitive to perturbations in initial than in boundary conditions.
From recent satellite data, we estimate that stratocumulus initial conditions are perturbed by mesoscale plumes of anthropogenic aerosol in at least 3\% of cases. Even for this lower bound, resolving mesoscale plume perturbations already doubles the aerosol-cloud-climate cooling of stratocumulus transitions as compared to previous estimates. Current methods for estimating aerosol-cloud-climate cooling do not resolve this disproportionate effect of mesoscale aerosol variability and therefore miss a notable contribution.
\end{abstract}

\section*{Introduction}
Stratocumulus cloud decks cover large parts of the global oceans, especially in the subtropics. They contribute almost half of the net cooling effect of clouds in the planetary energy balance by reflecting incident sunlight back to space~\cite{lecuyerReassessingEffectCloud2019}.
Aerosols affect stratocumulus by modulating cloud droplet number and rain formation, which can notably alter cloud radiative properties.
The magnitude of these radiative effects remains hard to quantify and makes aerosol-cloud interactions the dominant process to drive uncertainty in quantifying the anthropogenic forcing of the climate system~\cite{bellouinBoundingGlobalAerosol2020}.
While aerosol effects on cloud albedo through changes in cloud-droplet number and liquid-water path have been widely studied~\cite{twomeyPollutionPlanetaryAlbedo1974, albrechtAerosolsCloudMicrophysics1989, bellouinBoundingGlobalAerosol2020}, the response of cloud fraction to aerosol perturbations 
remains most uncertain because it is non-linear. 
The non-linearity of cloud fraction has been discussed in process studies and detected in satellite analyses of ship-tracks~\cite{yuanObservationalEvidenceStrong2023, mayerEarthCARERevealsDetails2026}.
Sub-linear, or buffered, responses to aerosol perturbations have been described~\cite{stevensUntanglingAerosolEffects2009, alinaghiColdPoolsMediate2025} as well as abrupt, super-linear changes in cloud fraction~\cite{sharonAerosolCloudMicrophysical2006, stevensEvaluationLargeEddySimulations2005, woodAircraftCaseStudy2011, yamaguchiRelationshipOpenCellular2015, feingoldReversibilityTransitionsClosed2015b, gryspeerdtConstrainingAerosolInfluence2016}.
The latter correspond to transitions between two distinct spatial patterns of stratocumulus -- closed and open cells.
Closed cells are characterized by high cloud fraction and are sustained by strong cloud-top radiative cooling, while open cells emerge from rain-evaporation-driven downdrafts and feature low cloud fraction~\cite{savic-jovcicStructureMesoscaleOrganization2008, xueAerosolEffectsClouds2008, glassmeierNetworkApproachPatterns2017, kazilMesoscaleOrganizationEntrainment2017}.

The Lagrangian evolution of stratocumulus decks, which extend over hundreds of kilometers, starts with their formation over the upwelling regions at the west coasts of the continents and follows their westward advection by the large-scale flow. Along these multi-day trajectories, stratocumulus decks start in their high-cloud fraction state and eventually break-up into cumulus cloud fields with low cloud fraction. For sufficiently clean aerosol background conditions, this stratocumulus-to-cumulus transition may proceed via the open-cell stratocumulus pattern, which involves drizzle~\cite{yamaguchiStratocumulusCumulusTransition2017, erfaniSimulatingAerosolLifecycle2022, sansomStrongControlStratocumulustocumulus2026}.
Under the present-day aerosol background climatology, this pathway occurs in ca.~30\% of trajectories~\cite{eastmanWindRainClosed2022} but a higher percentage is expected for cleaner, more pre-industrial, aerosol background conditions in the future.
Not only the transition pathway but also the timing of the transition is influenced by aerosols. 
In particular, high aerosol concentrations in the form of mesoscale pollution plumes, which cover spatial scales of tens to hundreds of kilometers and evolve over hours to days, may map onto open- and closed-cell stratocumulus decks and delay transitions~\cite{gorenExtensiveClosedCell2015,yamaguchiStratocumulusCumulusTransition2017,christensenAerosolsEnhanceCloud2020, erfaniSimulatingAerosolLifecycle2022, sansomStrongControlStratocumulustocumulus2026}.

Data that probes these processes remains limited. Computational limitations either do not allow to resolve mesoscale aerosol plumes and non-linear aerosol-cloud feedbacks in simulations, or they limit us to selected case studies or cannot sample the full parameter space of the system~\cite{yamaguchiStratocumulusCumulusTransition2017, gorenAnthropogenicAirPollution2019, prabhakaranEffectsIntermittentAerosol2024, prabhakaranAerosolCloudInteractions2026, diamondDrizzleDrivesModel2026}. At the same time, aerosol effects are hard to isolate in observational data~\cite{mulmenstadtRadiativeForcingAerosol2018, tippettWeakLiquidWater2024, zhangRadiativeForcing20202025}. Quantifying aerosol perturbations from satellite observations has been challenging, as passive imagers provide limited information on aerosol vertical distribution, and cannot reliably distinguish between aerosol types, leading to large uncertainties in constraining their potential for interacting with clouds~\cite{rosenfeldGlobalObservationsAerosolcloudprecipitationclimate2014, quaasConstrainingTwomeyEffect2020}. Additionally, estimates of aerosol effects on clouds rely on statistically disentangling co-varying aerosol and meteorology~\cite{myersObservationalConstraintsLow2021, wallAssessingEffectiveRadiative2022, andersenSensitivitiesCloudRadiative2023, zhangRadiativeForcing20202025, zelinkaRecentCloudTrends2026, ceppiEmergingLowcloudFeedback2026, roi-cohenSystematicObservationBasedEstimate2026}.
While opportunistic experiments can establish causality for local cloud responses to aerosol perturbations~\cite{christensenOpportunisticExperimentsConstrain2022, yuanObservationalEvidenceStrong2023, tollStrongAnthropogenicCloud2023}, constructing counterfactuals for aerosol effects on cloud evolution still requires controlling for meteorology~\cite{gryspeerdtObservingTimescalesAerosol2021, tippettWeakLiquidWater2024}.

We address these limitations by utilizing a physics-informed extrapolation of large-eddy simulation data in combination with recent aerosol retrievals from the EarthCARE satellite. We show that the radiative response of stratocumulus to concentrated but rare mesoscale aerosol plumes is at least as large as the response to diluted but prevalent background perturbations. Our argument builds on a key result: stratocumulus evolution is notably more sensitive to changes in its initial aerosol state than to changes of the large-scale boundary conditions. Thus, even rarely occurring perturbations to the initial state in the form of mesoscale aerosol plumes have a disproportionate radiative effect. The latter is not included in current estimates of the cloud-mediated aerosol forcing. 

\section*{Initial aerosol controls stratocumulus evolution}
\label{sec:CF adjustments}

We capture aerosol-stratocumulus interactions along Lagrangian trajectories by applying a data-driven dynamical-systems approach to detailed large-eddy simulations~\cite{hernandezAerosolMemoryStratocumulus2026}. We specifically model the mesoscale evolution of the relative cloud radiative effect $\textrm{rCRE}$, which combines cloud fraction $C$ and cloud albedo $A_\textrm{c}$ \citep{xieNewApproachSimultaneously2013}, where the latter accounts for cloud-albedo effects and liquid-water adjustments (see Supplementary Information):
\begin{align}
\label{eq:main}
\textrm{rCRE}(t) = A_\textrm{c}(t) \cdot C(t) = f_\textrm{rCRE}(N_\textrm{ini}, S_0, \overline{L}(t)).
\end{align}
It can be expressed as a function of an initial cloud-droplet number concentration $N_\textrm{ini}$ which evolves towards an asymptotic state that is determined by the large-scale aerosol background source $S_0$, and the magnitude of the asymptotic liquid-water path $\overline{L}(t)$, which depends on the changing large-scale background meteorology along Lagrangian trajectories.
The dependence of Eq.~\ref{eq:main} on both, initial and boundary conditions, reflects that aerosol-stratocumulus dynamics are transient due to a lack of timescale separation between mesoscale aerosol evolution and the evolution of large-scale meteorological conditions \cite{hernandezAerosolMemoryStratocumulus2026}.

\begin{figure}[t!]
\centering
\includegraphics[width=\textwidth]{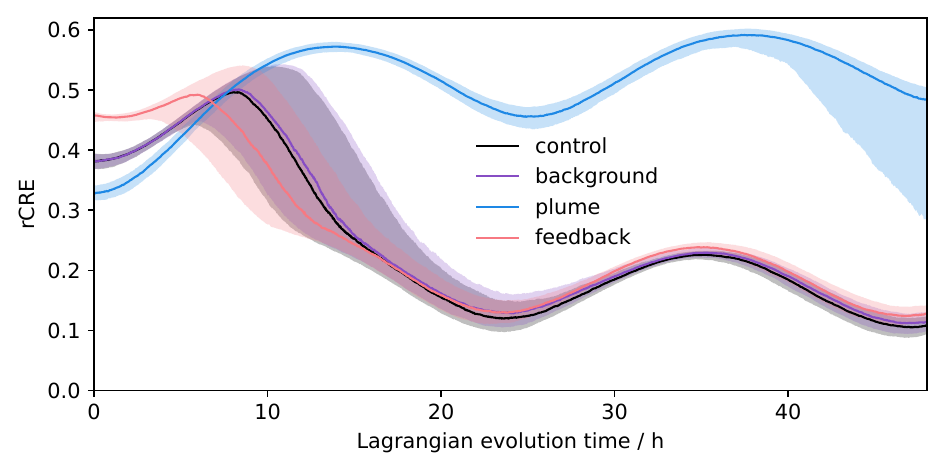}
\caption{\textbf{Evolution of relative cloud radiative effect} rCRE under Lagrangian advection as simulated by the multiscale dynamical system (Eq.~\ref{eq:main}) for the control case and perturbations by mesoscale aerosol plumes ($N_\textrm{ini}+100$\%), to the aerosol background conditions ($S_0+10$\%), and due to climate change (cloud feedback, $\overline{L}(t)+18$\%).
Lines show the median evolution, shadings represents the 25th-75th quantiles over a representative ensemble. See Supplementary Information for details on model and setup.}
\label{fig:2}
\end{figure}

The Lagrangian evolution of the aerosol-stratocumulus system (Eq.~\ref{eq:main}) features a transition from high to low cloud radiative effect rCRE (Fig.~\ref{fig:2}), which corresponds to the reduction in cloud fraction $C$ that is characteristic for the transition between the closed- and open-cell patterns of stratocumulus. 
The transition is abrupt and non-linear in time, and it is driven by the onset of rain formation and a positive aerosol-rain-wash-out feedback~\cite{bakerBistabilityCCNConcentrations1990, savic-jovcicStructureMesoscaleOrganization2008, wangModelingMesoscaleCellular2009}. This rCRE-evolution is modulated by a diurnal cycle and it is stochastic due to cloud-scale fluctuations (see Supplementary Information, \cite{hernandezAerosolMemoryStratocumulus2026}).

Our model (Eq.~\ref{eq:main}) allows for efficient exploration of stratocumulus radiative properties across its parameter space. We focus on a set of perturbations relative to a control case: a mesoscale aerosol pollution plume scenario (increased $N_\textrm{ini}$), an increased large-scale aerosol background source $S_0$ and a large-scale cloud-feedback perturbation (increased $\overline{L}(t)$). We quantify their effects across a representative ensemble (see Supplementary Information).

A stratocumulus trajectory that is perturbed by a mesoscale aerosol plume starts its evolution with an initial droplet number concentration $N_\textrm{ini}$ that is higher than in the control case. This corresponds to a slightly lower rCRE at the start of the evolution (Fig.~\ref{fig:2}) because we include the negative liquid-water-path adjustment in closed cells~\cite{glassmeierAerosolcloudclimateCoolingOverestimated2021} (Fig.~\ref{fig:rCRE_interpolated}). The initial-condition perturbation delays the break-up by delaying the onset of the aerosol-rain-wash-out feedback. Eventually, this fast feedback process removes the imprint of the initial condition and the cloud radiative effect will settle onto a value similar to the control case.

Changes to the boundary conditions, in contrast, modify the asymptotic state of the evolution rather than the initial conditions. An increased aerosol background corresponds to a stronger large-scale aerosol source $S_0$, which slightly delays the transition (Fig.~\ref{fig:2}). Climate change is projected to increase sea-surface temperature and reduce subsidence in the subtropical stratocumulus regions \cite{blosseyMarineLowCloud2013}. These changes to the meteorological background conditions correspond to an increase of the asymptotic liquid-water path $\overline{L}(t)$ of the system (see Supplementary Information). By favoring rain formation, this leads to an earlier transition. Both, background and feedback experiments eventually equilibrate to an open-cell state with increased rCRE compared to the control case.

\begin{figure}[t]
\centering
\includegraphics{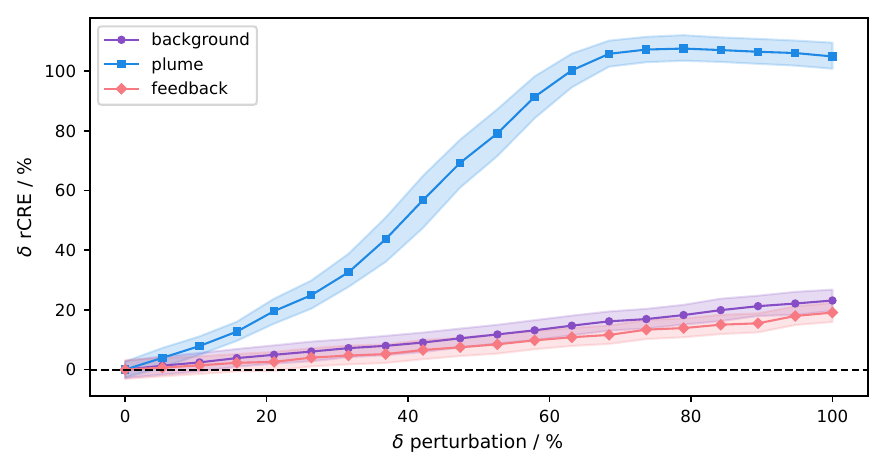}
\caption{\textbf{Non-linear sensitivity of stratocumulus cloud-radiative effect} rCRE to perturbations as in Fig.~\ref{fig:2} but of varied magnitude $\delta$, with 0\% corresponding to the control case. With $\delta \mathrm{rCRE}$ we indicate the percentage-change of 2-day mean rCRE compared to the control case. Points and line show the median response, shading represents the 25th-75th quantiles of the ensemble with initial cloud-droplet number of the control case is fixed to $N_\textrm{ini}^{\mathrm{control}} = 150~\mathrm{cm}^{-3}$.
See Supplementary Information for details.}
\label{fig:3}
\end{figure}

A delayed transition in general increases the integrated radiative effect along the trajectory, as the system remains in the high-cloud fraction, closed-cell state, for longer. The magnitude of the impact depends on the change in transition time between the control and perturbed cases.
The change in relative cloud radiative effect rCRE in response to plume perturbations clearly dominates over the response to aerosol-background and feedback perturbations (Fig.~\ref{fig:2}, Tab.~\ref{tab:combined}). This is on the one hand due to the fact that aerosol-background and feedback perturbations are typically moderate in strength compared to plume perturbations ($10-20$\% vs. $100$\%, Supplementary Information). However, a large part of the effect stems from stratocumulus being more sensitive to mesoscale plume perturbations than to boundary perturbations for a given perturbation strength (Fig~\ref{fig:3}). Additionally, the increase in transition time, and consequently the integrated radiative effect, is non-linear with sensitivity increased for intermediate perturbation strengths (Fig~\ref{fig:3}).

Plume-perturbations are exceptional in their sensitivity and non-linearity: the system's response to changes in the large-scale conditions that control the asymptotic state, i.e., aerosol background perturbations to $S_0$ and climate feedback to meteorological conditions $\overline{L}(t)$, is not only less sensitive but also approximately linear (Fig.~\ref{fig:3}). The special role of plume perturbations can be traced back to the droplet number $N$ being the bistable dimension of the aerosol-stratocumulus dynamical system \cite{hernandezAerosolMemoryStratocumulus2026}.
A high initial value for $N$ locks the system into the higher droplet-number state that persists and effectively delays rain-formation and transition to open cells. This persistence effect is due to a lack of timescale separation between the large-scale dynamics and the mesoscale dynamics of closed cells~\cite{hernandezAerosolMemoryStratocumulus2026}. 

\section*{Rare mesoscale aerosol plumes as effective as prevalent aerosol background forcing and cloud feedback}

While mesoscale aerosol plume perturbations dominate the cloud response along individual trajectories, their contribution to the radiative forcing of stratocumulus transitions is determined by the fraction of stratocumulus cloud fields exposed to such perturbations. By weighting their responses in cloud radiative effect with the area fraction $f_p$ that is subject to mesoscale aerosol plumes, or aerosol background, respectively, we can estimate their contribution to the global cloud-mediated aerosol forcing~\cite{woodAssessingPotentialEfficacy2021},
\begin{align}
\Delta F_p = - F_\circ \Phi_\textrm{atm} f_\textrm{Sc} f_\textrm{drizzle} f_p \Delta (\mathrm{rCRE})_p,
\label{eq:forcing}
\end{align}
based on the absolute difference between the 2-day mean relative cloud-radiative effect of the perturbed and corresponding control trajectories, $\Delta(\mathrm{rCRE})_p$, where $p \in \{\textrm{background, plume}\}$, $F_\circ = 400$\,W/m$^2$ denotes the mean incoming solar irradiance over the subtropics~\cite{benderFactorsControllingCloud2016}, $\Phi_\textrm{atm} = 0.7$ is an atmospheric correction, $f_\textrm{Sc}=0.077$ the fraction of Earth's surface covered by marine subtropical stratocumulus~\cite{myersObservationalConstraintsLow2021} and $f_\textrm{drizzle} = 1/3$ the fraction of Lagrangian stratocumulus trajectories that transition via drizzle to the open-cell state~\cite{eastmanWindRainClosed2022}. 

\begin{figure}[t]
\centering
\includegraphics[width=0.7\textwidth]{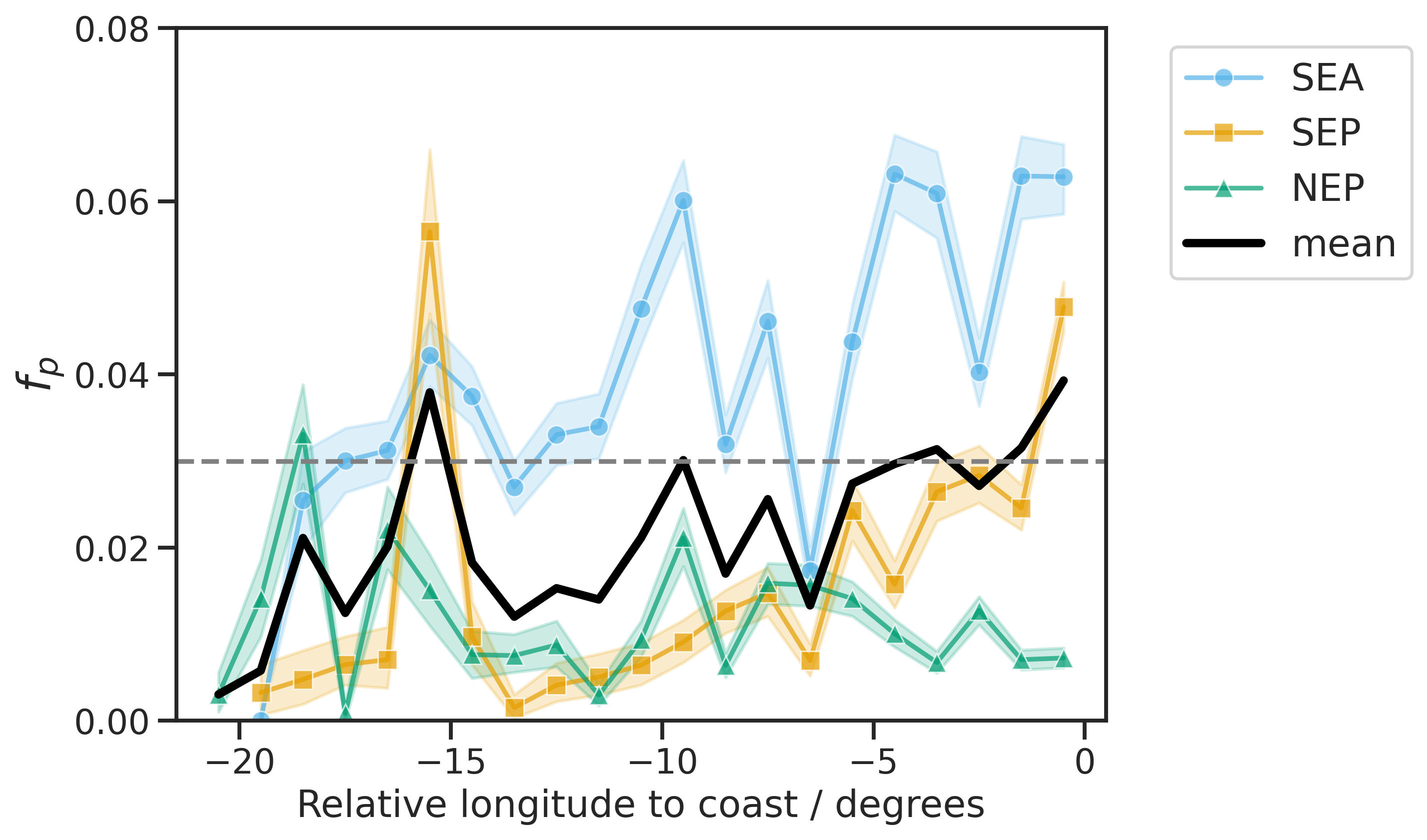}
\caption{
\textbf{Area fraction of anthropogenic aerosol plumes}, $f_\textrm{plume}$, as function of relative longitudinal distance to the coast for three major stratocumulus decks (SEA: Southeast Atlantic, SEP: Southeast Pacific SEP, NEP: Northeast Pacific) from EarthCARE satellite data (see Supplementary Information for details). Points and solid lines show mean values with the corresponding standard deviation as shading for the individual decks, the black line their overall mean value. The horizontal dashed line indicates the value of $f_\textrm{plume}=0.03$ used in this study.
}
\label{fig:EarthCARE}
\end{figure}

For the aerosol background we set $f_p=1$ because it affect all trajectories.
We obtain the fraction of stratocumulus subject to mesoscale plume perturbations from EarthCARE observations over the three major stratocumulus regions (Fig.~\ref{fig:EarthCARE}). Since boundary-layer aerosol can only be observed in cloud-free regions, we assume that aerosol conditions in cloud-free areas east of stratocumulus formation are representative for their initial aerosol configuration. We only classify unusually high anthropogenic aerosol loadings relative to regional climatology as plumes (see Supplementary Information), which results in a lower bound of $f_\textrm{plume} = 0.03$.

Even for this lower bound, mesoscale aerosol plumes already produce about as much cooling as the aerosol background perturbation (Tab.~\ref{tab:combined}). For comparison, we also estimate the radiative effect of the stratocumulus cloud feedback by applying Eq.~\ref{eq:forcing} to the corresponding changes in rCRE ($p=\textrm{feedback}$, $f_\textrm{feedback}=1$). The resulting cooling is comparable in magnitude to each, the background aerosol, and mesoscale plume, perturbations, respectively (Tab.~\ref{tab:combined}).

\begin{table*}[t]
\centering
\caption{\textbf{Summary statistics for the radiative response of stratocumulus transitions to perturbations}. The quantities $\delta C$, $\delta A_c$ and $\delta \mathrm{rCRE}$ denote percentage changes in the 2-day mean values of cloud fraction, cloud albedo and relative cloud-radiative effect, respectively, relative to the corresponding control trajectories, while $\Delta\textrm{rCRE}$ denotes the absolute difference. $\Delta F_p$ is computed from Eq.~\ref{eq:forcing} using the area fractions $f_p$ listed here. Tabulated are ensemble medians, with the 25th and 75th percentiles in brackets. Simulation settings are the same as for~Fig.~\ref{fig:2} (see Supplementary Information for details).}
\vspace{8pt} 
\resizebox{\textwidth}{!}{
\begin{tabular}{l
                S[table-format=3.0] @{\,} l
                S[table-format=3.0] @{\,} l
                S[table-format=3.0] @{\,} l
                S[table-format=1.2]
                S[table-format=1.2] @{\,} l
                S[table-format=1.2] @{\,} l}
\hline
 &
\multicolumn{2}{c}{$\delta$ C} &
\multicolumn{2}{c}{$\delta \textrm{A}_c$} &
\multicolumn{2}{c}{$\delta$ \textrm{rCRE}} &
\multicolumn{2}{c}{$\Delta\textrm{rCRE}$} &
\multicolumn{1}{c}{$f_p$} &
\multicolumn{2}{c}{$\Delta F_p$\,/\,$\textrm{W\,m}^{-2}$} \\
\hline
Aerosol background
& 3  & {[-1,6]}
& 1  & {[0,2]}
& 3  & {[-1,6]}
& 0.01 & {[0.00,0.01]}
& 1.00 
& -0.04 & {[-0.11,0.01]}\\

Aerosol plume
& 112 & {[88,132]}
& 44 & {[37,52]}
& 100 & {[78,118]}
& 0.24 & {[0.20,0.28]}
& 0.03 
& -0.05 & {[-0.06,-0.04]}\\

Cloud feedback
& -1  & {[-4,2]}
& 2  & {[1,3]}
& 2  & {[-1,6]}
& 0.01 & {[0.00, 0.01]}
& 1.00 
& -0.04 & {[-0.10, 0.02]}\\

\hline
\end{tabular}
}
\label{tab:combined}
\end{table*}

\section*{Implications of non-linear and multiscale aerosol-cloud physics for recent and future aerosol forcing}

The disproportionate contribution of mesoscale aerosol plumes to the radiative forcing results from two distinctive properties of atmospheric aerosols: (i) aerosol dynamics evolve on meso-timescales, which keeps the state of aerosol-stratocumulus system transient (Eq.~\ref{eq:main},~\cite{hernandezAerosolMemoryStratocumulus2026}), and (ii) anthropogenic aerosols feature notable mesoscale spatial variability (Fig.~\ref{fig:EarthCARE}), as localized anthropogenic sources generate concentrated plumes which are emitted into a background that is much weaker due to the comparably short lifetimes of atmospheric aerosol.
The need to account for this multiscale nature of aerosol-cloud interactions along with the non-linear aspects of their dynamics (Figs.~\ref{fig:2},~\ref{fig:3}) has important implications for current assessments of the cloud-mediated aerosol forcing from both simulation and satellite data.

While km-scale simulations can resolve mesoscale aerosol plumes~\cite{suzukiGlobalCloudsystemresolvingSimulation2008, weissICONHAMlite10Simulating2025, huangEvaluationE3SMSimulated2025}, current aerosol emission inventories lack a comparably high resolution, especially in time and remain subject to substantial uncertainties in Southern Hemisphere regions~\cite{lyuDevelopmentUnitedStates2025, guevaraCopernicusAtmosphereMonitoring2021, smithOpinionCoordinatedDevelopment2022}. 
Using coarse emission inventories means that mesoscale aerosol plumes are too quickly diluted into the aerosol background. Their effect on stratocumulus is accounted for through the weaker sensitivity of a background forcing, which is increased slightly, rather than the stronger mesoscale plume sensitivity (Fig.~\ref{fig:3}). In addition to high-resolution emission inventories, capturing the aerosol-wash-out feedbacks that drive the non-linearity of the closed- to open-cell transitions requires prognostic, interactive aerosols in km-scale models, which are currently under development~\cite{gotoImpactsDoublemomentBulk2024, weissICONHAMlite10Simulating2025, mahfouzPrescribingAerosolEffective2025, fast4modeModalAerosol2026a}. Finally, km-scale models still retain some of the long-standing biases in representing stratocumulus liquid-water path and cloud fraction~\cite{ahlgrimmUnderstandingGlobalModel2018, leeResolvingAwayStratocumulus2022, nowakFirstLookGlobal2025}.

To disentangle the cloud-mediated aerosol forcing from meteorological co-variability in observations, aerosols have recently be included as cloud-controlling factor in satellite studies~\cite{andersenSensitivitiesCloudRadiative2023, zelinkaRecentCloudTrends2026, ceppiEmergingLowcloudFeedback2026}. Cloud-controlling factor analysis has been limited to large-scale boundary controls and typically assume linear sensitivities not explicitly conditioned on the initial state. While our results support the linearity assumption for large-scale conditions, together with the background aerosol, including the initial aerosol conditions as a cloud-controlling factor is specifically expected to increase the share of variability attributed to aerosol cooling.

Due to their insufficient accounting for mesoscale aerosol variability, both, model and observation-based estimates of the cloud-mediated aerosol forcing, therefore have to be considered underestimations.
This notably also applies to the recent increase in Earth's energy-flux imbalance~\cite{parkNegligibleContributionAerosols2025, ceppiEmergingLowcloudFeedback2026}. Here, mesoscale plumes offer a process-based explanation for an aerosol forcing stronger than currently assessed, which would close an important gap in our understanding~\cite{stevensEarthsNetIncoming2026}.

While aerosols and their interaction with stratocumulus might be a particularly pronounced example, our results highlight that cloud-climate interactions emerge from non-linear and mesoscale dynamics.
As demonstrated, they cannot be analyzed by assuming a scale separation between the cloud-formation scale and the large-scale cloud controls, which would allow aerosol-cloud dynamics to equilibrate to a large-scale controlled steady state. Instead, we need to account for the system's transient and multiscale nature.

\clearpage

\section*{Aknowledgements}
We are grateful to Takanobu Yamaguchi and Graham Feingold for the simulations described in~\citet{glassmeierEmulatorApproachStratocumulus2019}. BH and FG acknowledge support from The Branco Weiss Fellowship ‐ Society in Science, administered by ETH Zurich. FG also acknowledges support by the European Union (ERC, MesoClou, 101117462). Views and opinions expressed are however those of the authors only and do not necessarily reflect those of the European Union or the European Research Council Executive Agency. Neither the European Union nor the granting authority can be held responsible for them.

\section*{Supporting Information}

\subsection*{Multiscale model for aerosol-stratocumulus interactions}

Following~\citet{hernandezAerosolMemoryStratocumulus2026}, we address the limitations of simulations and observations in accounting for mesoscale aerosol-stratocumulus dynamics by modeling stratocumulus as a multiscale dynamical system that is physics-informed and data-driven,

\begin{equation}
\label{eq:evolution}
\begin{split}
\frac{d}{dt}
\begin{pmatrix}
N\\
L
\end{pmatrix}
&=
\begin{pmatrix}
-\beta N^2 + \dfrac{1}{z(t)}\!\left(S_0 - f_\mathrm{P}(N,L)\right)\\[1ex]
-\dfrac{L - \overline{L}(t)f_\textrm{L}(N)}{\tau(N)}
\end{pmatrix} +
\epsilon
\mathbf{\xi},
\end{split}
\end{equation}
with mesoscale, i.e.\,cloud-field, means of cloud droplet number $N$ and liquid-water path $L$ as variables.

The large-scale influence is prescribed through the aerosol background source $S_0$, inversion height $z(t)$, and asymptotic mean liquid water path $\overline{L}(t)$, with their values and time dependence taken from~\citet{yamaguchiStratocumulusCumulusTransition2017}. As the impact of $z(t)$ on rCRE is minor compared to the other two large-scale parameters, we omit it as an explicit dependence in Eq.~\ref{eq:main}. The mesoscale evolution of the cloud field is explicitly resolved by the model (first right-hand-side term of Eq.~\ref{eq:evolution}) and captures the relevant processes and feedbacks of stratocumulus cloud fields. Following~\citet{bakerBistabilityCCNConcentrations1990}, aerosol dynamics include precipitation through the piecewise sink $f_\mathrm{P}$ and a coagulation sink with coefficient $\beta$. Following~\citet{glassmeierAerosolcloudclimateCoolingOverestimated2021}, liquid water path $L$ relaxes towards a steady state that is prescribed by the large-scale conditions. Through the $N$-dependent relaxation timescale and asymptotic pre-factor $f_\mathrm{L}$, this formulation implicitly accounts for important mesoscale adjustment processes such as cloud-top entrainment and radiative cooling. Both are piecewise terms representing the distinct adjustments of closed- and open-cell regimes~\cite{hoffmannImpactAerosolCloud2024}. Sub-mesoscale fluctuations are represented by additive white noise, $\xi$, with fixed amplitude $\epsilon$ constrained by LES data from~\citet{glassmeierEmulatorApproachStratocumulus2019}. A complete model description can be found in~\citet{hernandezAerosolMemoryStratocumulus2026}.

Following~\citet{glassmeierEmulatorApproachStratocumulus2019}, stratocumulus albedo $A_c$, cloud fraction $C$, and relative cloud radiative effect $\textrm{rCRE}=A_c\cdot C$~\cite{xieNewApproachSimultaneously2013} can be emulated as function of $N$ and $L$ (Figs.~\ref{fig:CF_interpolated}--\ref{fig:rCRE_interpolated}),
\begin{align}
\textrm{rCRE}=f_\textrm{rCRE}(N, L), \quad C= f_C(N, L), \quad A_c= f_{A_c}(N, L),
\label{eq:cloud_fraction}
\end{align}
where $f_{A_c}$ being a function of $N$ and $L$ can account for the radiative effects of the cloud-albedo effect and liquid-water path adjustments, respectively.

The Lagrangian evolution of stratocumulus corresponds to a temporal evolution of the large-scale meteorological boundary conditions, which is modulated by the diurnal cycle (Fig.~\ref{fig:forcing}). 
In our model Eq.~\ref{eq:evolution} this corresponds to time-dependent magnitude of the asymptotic liquid path $\overline{L}(t)$, which combines a linear increase $\overline{L}_{\mathrm{lin}}$ with a periodic diurnal cycle $\overline{L}_{\mathrm{diurn}}$:
\begin{equation}
\overline{L}(t) = \overline{L}_{\mathrm{lin}}(t) + \overline{L}_{\mathrm{diurn}}(t)
\end{equation}
All other model parameters are fixed to the configuration of~\citet{hernandezAerosolMemoryStratocumulus2026}. 

\subsection*{Perturbation experiments}

We consider four different experiments: a control case with all parameters fixed to the configuration described above, a setup with increased aerosol background, a cloud-feedback scenario, and a setup with a mesoscale pollution plume.
The industrial increase of the aerosol background is captured by a 10\% increase in the large-scale aerosol source~\cite{bellouinBoundingGlobalAerosol2020}: 
\begin{align}
S_0^\textrm{background}=1.1\,S_0
\end{align}
Following \citet{blosseyMarineLowCloud2013}, the stratocumulus cloud feedback corresponds to an increase of the unperturbed asymptotic liquid water path and inversion height as:
\begin{align}
\overline{L}^{\mathrm{feedback}}(t) & = 1.18\,\overline{L}_{\mathrm{lin}}(t) + \overline{L}_{\mathrm{diurn}}(t),\\
z^{\mathrm{feedback}}(t) & =1.17\,z(t)
\end{align}
Increasing the diurnal amplitude by the same 18\% does not materially change the results. In Fig.~\ref{fig:3}, when exploring the impact of perturbation amplitude on rCRE, asymptotic liquid water path and inversion height are modified by the same percentage increase for simplicity.
Based on \citet{tollWeakAverageLiquidcloudwater2019}, we consider a mesoscale perturbation in the form of a mesoscale pollution plume to an air mass that is advected into the stratocumulus-formation regions by perturbing the initial cloud-droplet number,
\begin{align}
    N_\textrm{ini}^\textrm{plume} = 2N_\textrm{ini}^{\mathrm{control}}.
\end{align}

Due to its equilibration timescale that is short compared to the $N$-dynamics of closed cells \cite{hernandezAerosolMemoryStratocumulus2026}, the initial liquid-water path $L_\textrm{ini}$ is set to the asymptotic mean-liquid water path $\overline{L}(t=0)$, which is determined by the initial large-scale condition (Fig.~\ref{fig:rCRE_interpolated}). Accordingly, Eq.~\ref{eq:main} in the main text does not have to be considered a function of $L_\textrm{ini}$. For plume perturbations, due to the change in initial droplet number concentration, this means that the initial condition is equilibrated to 
\begin{equation}
L_\textrm{ini}^\textrm{plume} = \overline{L}(t=0)f_L(N_\textrm{ini}^\textrm{plume}). 
\end{equation}
Similarly, for feedback perturbations, 
\begin{equation}
L_\textrm{ini}^\textrm{feedback} = \overline{L}^\textrm{feedback}(t=0)f_L(N_\textrm{ini}^{\mathrm{control}}).
\end{equation}
This equilibration to the $L$-steady-state before advection does not qualitatively change the results reported in the main text because the response of the mean rCRE along the trajectory is linear with respect to changes in initial, non-equilibrated liquid water path values (Fig.~\ref{fig:rCRE_sensitivity_L}).

\subsection*{Ensemble design}

Results for changes in rCRE due to these different 
perturbations are based on large ensembles of simulations that intregrate Eq.~\ref{eq:evolution} for two days using an Itô Euler–Maruyama scheme with a timestep of $10$ seconds. 
The main results (Fig.~\ref{fig:2}, Tab.~\ref{tab:combined}) are based on a large initial-condition ensemble of 1000 trajectories with different $N_{\textrm{ini}}^{\mathrm{control}}$. For each of the ensemble members, we simulate both the control case as well as the three types of perturbed trajectories (feedback, background, and plume). The initial conditions of the control runs are uniformly sampled in log-space by $N_{\textrm{ini}}^{\mathrm{control}} \in [100,200]~\mathrm{cm^{-3}}$, chosen as representative of high-cloud fraction closed-cell stratocumulus fields~\cite{gryspeerdtObservingShorttimescaleCloud2022} that transition during the prescribed Lagrangian evolution. This initial range happens to cover the highest sensitivities of trajectory-mean rCRE to changes in $N_{\textrm{ini}}^{\mathrm{control}}$ (Fig.~\ref{fig:rCRE_sensitivity_N}). 

As our model Eq.~\ref{eq:evolution} is linear in its other controls, i.e. initial liquid-water path $L_\textrm{ini}$, large-scale aerosol source $S_0$, and large-scale liquid-water path $\overline{L}$ (Fig.~\ref{fig:3}, Fig.~\ref{fig:rCRE_sensitivity_L}), our results do not depend on their variability. We therefore do not vary them in our ensembles but instead use their typical climatological values.

For the sensitivity analysis (Fig.~\ref{fig:3}, Fig.~\ref{fig:rCRE_sensitivity_N}, Fig.~\ref{fig:rCRE_sensitivity_L}), each reported value and associated uncertainty range corresponds to smaller ensembles (100 members), constructed without any changes in initial conditions or parameter values, but only to account for sub-mesoscale variability (noise term in Eq.~\ref{eq:evolution}).
 
\subsection*{EarthCARE analysis}
The Earth Cloud, Aerosol and Radiation Explorer (EarthCARE) is a polar orbiting satellite, launched in May~2024. 
We use observations from EarthCARE's ATmospheric LIDar (ATLID) to estimate aerosol plume occurrence in subtropical stratocumulus regions. Thanks to its high-spectral-resolution lidar capabilities, ATLID provides improved extinction retrievals and aerosol typing compared to previous satellite missions \citep{vanzadelhoffDetectionAerosolCloud2023, donovanEarthCARELidarCloud2024}. We use the AC-TC and A-EBD products (baseline BA; August 2024 to November 2025), which together provide vertically resolved aerosol type and extinction profiles \citep{wandingerHETEACHybridEndToEnd2023,vanzadelhoffDetectionAerosolCloud2023,donovanEarthCARELidarCloud2024}.

The analysis focuses on anthropogenic aerosol in the boundary layer of three well-established stratocumulus regions: the Southeast Pacific (SEP), Northeast Pacific (NEP), and Southeast Atlantic (SEA), each covering 20° × 20° \citep{woodSpatialVariabilityLiquid2006,woodOpenCellularStructure2008,muhlbauerClimatologyStratocumulusCloud2014,mohrmannIdentifyingMeteorologicalInfluences2021,fonsInvestigatingSignStratocumulus2024,mayerEarthCARERevealsDetails2026}. Only aerosol within the sub-cloud layer is considered, as this aerosol is most likely to interact with the clouds. The sub-cloud layer is derived by smoothing and extrapolating the AC-TC cloud-base heights of stratocumulus clouds. Since lidar instruments cannot observe beneath optically thick clouds, only cloud-gap measurements are used with a cloud-edge-buffer of 5\,km to reduce contamination. Additional quality filtering removes attenuated profiles, low-quality retrievals, and profiles with fewer than three valid vertical gates in the sub-cloud layer.
For each valid sub-cloud profile we derive mean extinction coefficients for all aerosol ($\alpha^{\mathrm{all}}$) and continental pollution ($\alpha^{\mathrm{cont.  pollution}}$). 

Defining plumes is challenging because cloud gaps are often small relative to plume extent, making local background estimates unreliable. We therefore use the regional frequency distribution of $\alpha^{\mathrm{all}}$ instead of a local anomaly approach. For each stratocumulus region, the knee of this distribution marks the transition from the common, low-extinction background population to the much less frequent high-extinction tail: 170, 189, and 221~Mm$^{-1}$ for the SEP, NEP, and SEA region respectively. Values above these thresholds represent unusually enhanced aerosol loading relative to the regional climatology and are classified as plumes.
For anthropogenic plumes, aerosol must additionally be classified as continental pollution and extend over at least three vertical gates (300\,m).
Using this approach, we estimate an average anthropogenic plume fraction of around 3\% near the coast (see Fig.~\ref{fig:EarthCARE}). 

For context, lidar field campaigns report extinction coefficients of roughly 10--60~Mm$^{-1}$ for clean marine boundary layers \citep{ferrareAirborneHSRL2Measurements2023} and 90--180~Mm$^{-1}$ for anthropogenic pollution transported over the ocean \citep{frankeOneyearObservationsParticle2001,ansmannEuropeanPollutionOutbreaks2001,schmidColumnClosureStudies2003,mattisMultiyearAerosolObservations2004,redemannClearcolumnClosureStudies2003}. Fresh urban and industrial plumes typically range about 190--300~Mm$^{-1}$\citep{hartleyPropertiesAerosolsAloft2000,holbenEmergingGroundbasedAerosol2001,mattisMultiyearAerosolObservations2004,matthiasVerticalAerosolDistribution2004}. The thresholds derived here therefore fall between the upper range reported for anthropogenic pollution plumes over the ocean and lower range of fresh anthropogenic plumes. Consequently, our approach primarily identifies strongly polluted aerosol layers after an initial dilution of fresh emission while excluding weaker or more diluted pollution events.

The plume fraction estimate of 3\% is intentionally conservative, counting only high-extinction plume segments. Continental pollution occurs much more frequently (about 30\% of sub-cloud-layer profiles) but mostly with lower extinction values, hence what we would consider diluted/background. Thus our estimate can be considered a lower bound for the mesoscale plume fraction, as lower concentration plume areas are omitted.

\setcounter{figure}{0}
\renewcommand{\thefigure}{S\arabic{figure}}

\newpage
\begin{figure}
\centering
\includegraphics{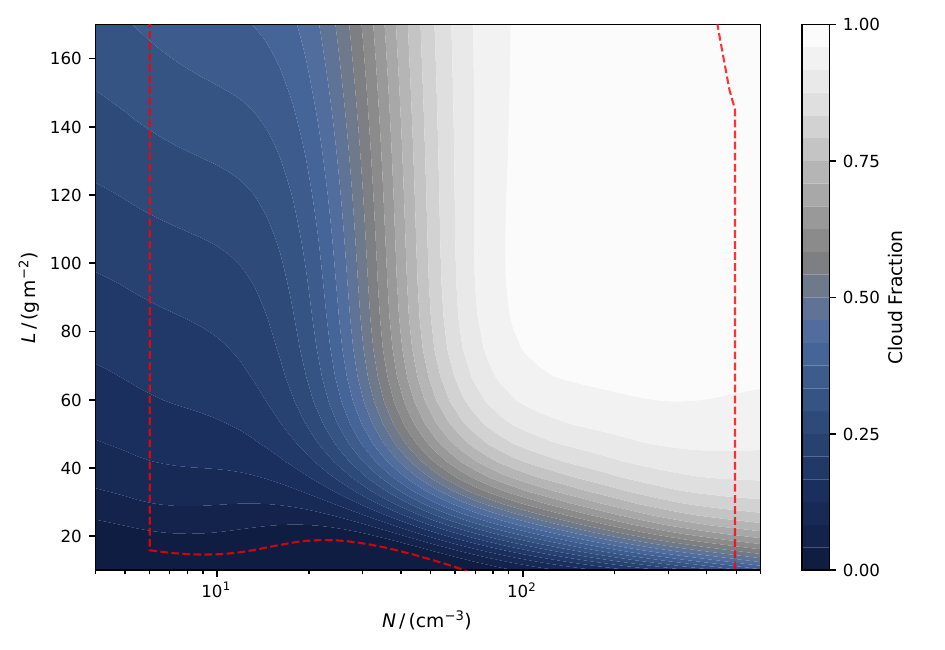}
\caption{Emulator for cloud fraction $C$ as function of cloud-droplet number $N$ and liquid-water path $L$ as in GF19. The original region emulated by \citet{glassmeierEmulatorApproachStratocumulus2019} is highlighted by the red dashed line. Values outside this range were obtained by bilinear extrapolation to cover the full relevant $N$–$L$ space. The simulated trajectories remain almost completely within the original emulated region.}
\label{fig:CF_interpolated}
\end{figure}

\begin{figure}
\centering
\includegraphics{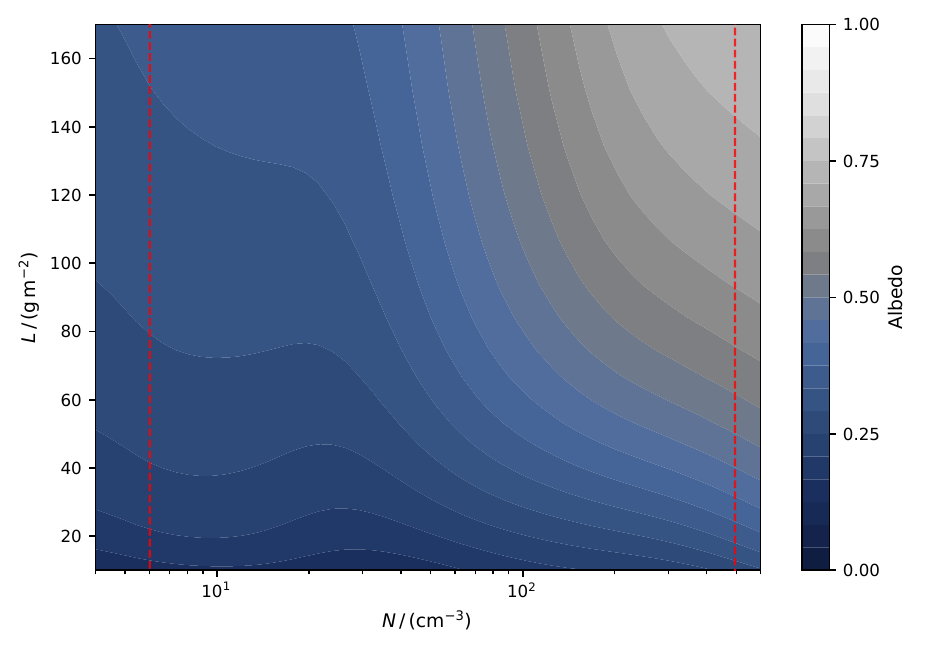}
\caption{Same as in Fig.~\ref{fig:CF_interpolated} but for cloud albedo $A_\textrm{c}$.}
\label{fig:Albedo_interpolated}
\end{figure}

\begin{figure}
\centering
\includegraphics{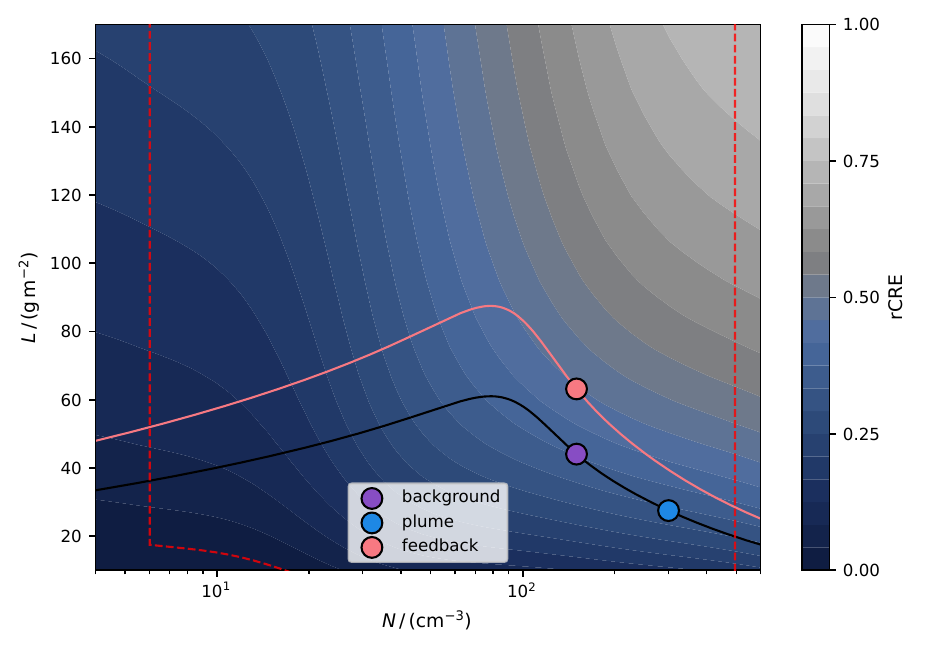}
\caption{Same as in Fig.~\ref{fig:CF_interpolated} but for the relative cloud radiative effect $\textrm{rCRE}=C \cdot A_C$. Black line corresponds to the asymptotic liquid water path at the beginning of the evolution, $L_\textrm{ini} = \overline{L}(t=0)f_\textrm{L}(N)$, for the control case, while the feedback one is shown in coral. Circles represent the starting point of the trajectories for $N_{\mathrm{ini}}^{\mathrm{control}} = 150~\mathrm{cm^{-3}}$ (background and control have the same initial condition).}
\label{fig:rCRE_interpolated}
\end{figure}

\begin{figure}
\centering
\includegraphics{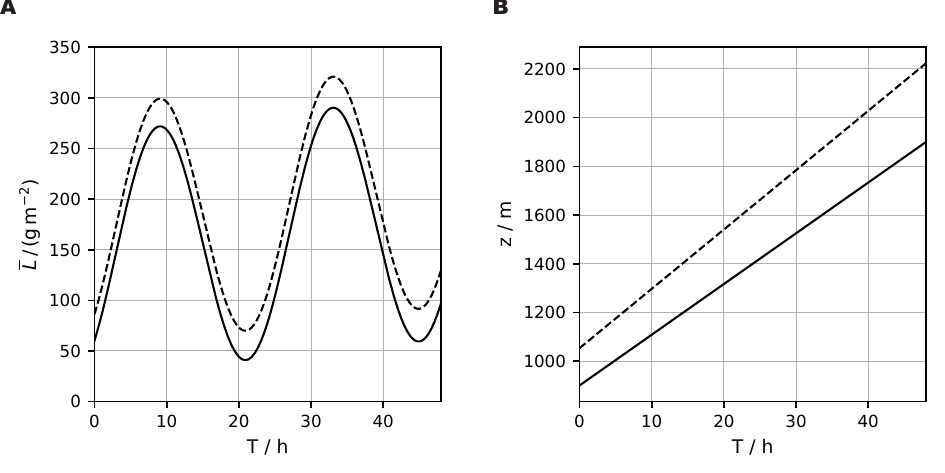}
\caption{Timeseries of (A) asymptotic liquid-water path $\overline{L}(t)$ and (B) inversion height $z(t)$ for 2-day Lagrangian simulations, based on simulation output by~\citet{yamaguchiStratocumulusCumulusTransition2017} (non-precipitating trajectory). Solid lines correspond to the control (present day) case, whereas dashed lines corresponds to the perturbed-climate P2S case of \citet{blosseyMarineLowCloud2013} (SST increased by 2~K and subsidence reduced by $11\,\%$), used for cloud-feedback experiments.}
\label{fig:forcing}
\end{figure}

\begin{figure}
\centering
\includegraphics{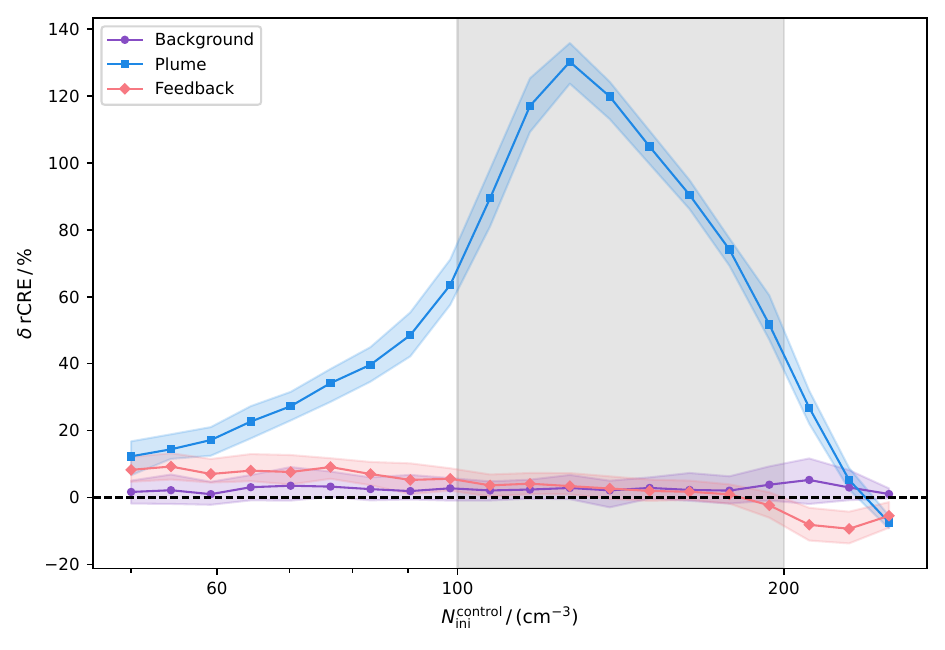}
\caption{State-dependence of the relative change over the 2-day evolution $\delta \mathrm{rCRE}$ on the initial cloud-droplet number $N_{\mathrm{ini}}^{\mathrm{control}}$ of the control case. Perturbation strengths are fixed to their typical values. Grey shading shows the $N_{\mathrm{ini}}^{\mathrm{control}}$ range used in Fig.~\ref{fig:2} and Tab.~\ref{tab:combined}. Points shows the median response, shading represents the 25th-75th quantiles.}
\label{fig:rCRE_sensitivity_N}
\end{figure}

\begin{figure}
\centering
\includegraphics{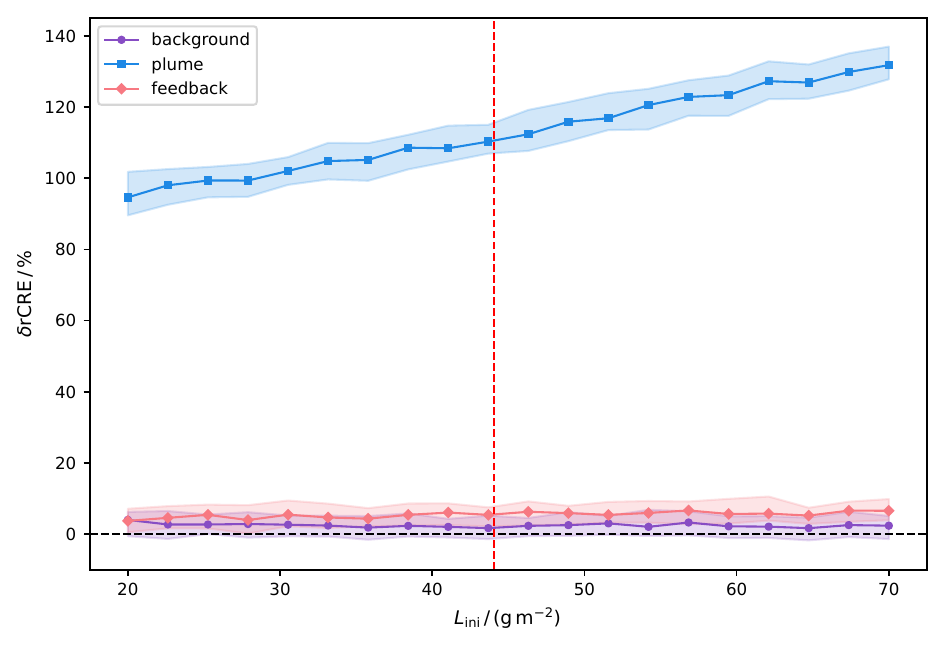}
\caption{Same as Fig.~\ref{fig:rCRE_sensitivity_N} but for $L_\textrm{ini}$. Initial droplet number $N_\textrm{ini}^{\mathrm{control}}$ of the control is fixed to $150\,\mathrm{cm}^{-3}$. Red dashed line indicates the value corresponding to the asymptotic state, $L_\textrm{ini} = \overline{L}(t=0)f_L(N_\mathrm{ini}^{\mathrm{control}})$.}
\label{fig:rCRE_sensitivity_L}
\end{figure}

\clearpage

\bibliographystyle{unsrtnat-initials-doi}
\bibliography{references} 

@article{gryspeerdtObservingTimescalesAerosol2021,
  title = {Observing the Timescales of Aerosol--Cloud Interactions in Snapshot Satellite Images},
  author = {Gryspeerdt, Edward and Goren, Tom and Smith, Tristan W. P.},
  year = 2021,
  month = apr,
  journal = {Atmospheric Chemistry and Physics},
  volume = {21},
  number = {8},
  pages = {6093--6109},
  publisher = {Copernicus GmbH},
  issn = {1680-7316},
  doi = {10.5194/acp-21-6093-2021},
  langid = {english}
}

@article{gorenAnthropogenicAirPollution2019,
  title = {Anthropogenic {{Air Pollution Delays Marine Stratocumulus Breakup}} to {{Open Cells}}},
  author = {Goren, Tom and Kazil, Jan and Hoffmann, Fabian and Yamaguchi, Takanobu and Feingold, Graham},
  year = 2019,
  month = dec,
  journal = {Geophysical Research Letters},
  volume = {46},
  number = {23},
  pages = {14135--14144},
  issn = {0094-8276, 1944-8007},
  doi = {10.1029/2019GL085412},
  langid = {english}
}

@article{guevaraCopernicusAtmosphereMonitoring2021,
  title = {Copernicus {{Atmosphere Monitoring Service TEMPOral}} Profiles ({{CAMS-TEMPO}}): Global and {{European}} Emission Temporal Profile Maps for Atmospheric Chemistry Modelling},
  shorttitle = {Copernicus {{Atmosphere Monitoring Service TEMPOral}} Profiles ({{CAMS-TEMPO}})},
  author = {Guevara, Marc and Jorba, Oriol and Tena, Carles and Denier Van Der Gon, Hugo and Kuenen, Jeroen and Elguindi, Nellie and Darras, Sabine and Granier, Claire and {P{\'e}rez Garc{\'i}a-Pando}, Carlos},
  year = 2021,
  month = feb,
  journal = {Earth System Science Data},
  volume = {13},
  number = {2},
  pages = {367--404},
  issn = {1866-3516},
  doi = {10.5194/essd-13-367-2021},
  copyright = {https://creativecommons.org/licenses/by/4.0/},
  langid = {english}
}

@article{smithOpinionCoordinatedDevelopment2022,
  title = {Opinion: {{Coordinated}} Development of Emission Inventories for Climate Forcers and Air Pollutants},
  shorttitle = {Opinion},
  author = {Smith, Steven J. and McDuffie, Erin E. and Charles, Molly},
  year = 2022,
  month = oct,
  journal = {Atmospheric Chemistry and Physics},
  volume = {22},
  number = {19},
  pages = {13201--13218},
  issn = {1680-7324},
  doi = {10.5194/acp-22-13201-2022},
  copyright = {https://creativecommons.org/licenses/by/4.0/},
  langid = {english}
}

@article{twomeyPollutionPlanetaryAlbedo1974,
  title = {Pollution and the Planetary Albedo},
  author = {Twomey, S.},
  year = 1974,
  month = dec,
  journal = {Atmospheric Environment (1967)},
  volume = {8},
  number = {12},
  pages = {1251--1256},
  issn = {00046981},
  doi = {10.1016/0004-6981(74)90004-3},
  copyright = {https://www.elsevier.com/tdm/userlicense/1.0/},
  langid = {english}
}

@article{ahlgrimmUnderstandingGlobalModel2018,
  title   = {Understanding global model systematic shortwave radiation errors in subtropical marine boundary layer cloud regimes},
  author = {Ahlgrimm, Maike and Forbes, Richard M. and Hogan, Robin J. and Sandu, Irina},
  year = 2018,
  month = aug,
  journal = {Journal of Advances in Modeling Earth Systems},
  volume = {10},
  number = {8},
  pages = {2042--2060},
  issn = {1942-2466},
  doi = {10.1029/2018MS001346}
}

@article{albrechtAerosolsCloudMicrophysics1989,
  title = {Aerosols, Cloud Microphysics, and Fractional Cloudiness},
  author = {Albrecht, Bruce A.},
  year = 1989,
  month = sep,
  journal = {Science},
  volume = {245},
  number = {4923},
  pages = {1227--1230},
  issn = {0036-8075, 1095-9203},
  doi = {10.1126/science.245.4923.1227},
  langid = {english}
}

@article{alinaghiColdPoolsMediate2025,
  title = {Cold Pools Mediate Mesoscale Adjustments of Trade-Cumulus Fields to Changes in Cloud Droplet Number Concentration},
  author = {Alinaghi, Pouriya and Jansson, Fredrik and Bl{\'a}zquez, Daniel A. and Glassmeier, Franziska},
  year = 2025,
  month = jun,
  journal = {Atmospheric Chemistry and Physics},
  volume = {25},
  number = {12},
  pages = {6121--6139},
  publisher = {Copernicus GmbH},
  issn = {1680-7316},
  doi = {10.5194/acp-25-6121-2025},
}

@article{andersenSensitivitiesCloudRadiative2023,
  title = {Sensitivities of Cloud Radiative Effects to Large-Scale Meteorology and Aerosols from Global Observations},
  author = {Andersen, Hendrik and Cermak, Jan and Douglas, Alyson and Myers, Timothy A. and Nowack, Peer and Stier, Philip and Wall, Casey J. and Wilson Kemsley, Sarah},
  year = 2023,
  month = sep,
  journal = {Atmospheric Chemistry and Physics},
  volume = {23},
  number = {18},
  pages = {10775--10794},
  issn = {1680-7324},
  doi = {10.5194/acp-23-10775-2023},
  copyright = {https://creativecommons.org/licenses/by/4.0/},
  langid = {english}
}

@article{ansmannEuropeanPollutionOutbreaks2001,
  title = {European Pollution Outbreaks during {{ACE}} 2: {{Lofted}} Aerosol Plumes Observed with {{Raman}} Lidar at the {{Portuguese}} Coast},
  shorttitle = {European Pollution Outbreaks during {{ACE}} 2},
  author = {Ansmann, Albert and Wagner, Frank and Althausen, Dietrich and M{\"u}ller, Detlef and Herber, Andreas and Wandinger, Ulla},
  year = 2001,
  month = sep,
  journal = {Journal of Geophysical Research: Atmospheres},
  volume = {106},
  number = {D18},
  pages = {20725--20733},
  issn = {0148-0227},
  doi = {10.1029/2000JD000091},
  copyright = {http://onlinelibrary.wiley.com/termsAndConditions\#vor},
  langid = {english}
}

@article{bakerBistabilityCCNConcentrations1990,
  title = {Bistability of {{CCN}} Concentrations and Thermodynamics in the Cloud-Topped Boundary Layer},
  author = {Baker, Marcia B. and Charlson, Robert J.},
  year = 1990,
  month = may,
  journal = {Nature},
  volume = {345},
  number = {6271},
  pages = {142--145},
  publisher = {Nature Publishing Group},
  issn = {1476-4687},
  doi = {10.1038/345142a0},
  copyright = {1990 Springer Nature Limited},
  langid = {english}
}

@article{bellouinBoundingGlobalAerosol2020,
  title = {Bounding {{Global Aerosol Radiative Forcing}} of {{Climate Change}}},
  author = {Bellouin, N. and Quaas, J. and Gryspeerdt, E. and Kinne, S. and Stier, P. and {Watson-Parris}, D. and Boucher, O. and Carslaw, K. S. and Christensen, M. and Daniau, A.-L. and Dufresne, J.-L. and Feingold, G. and Fiedler, S. and Forster, P. and Gettelman, A. and Haywood, J. M. and Lohmann, U. and Malavelle, F. and Mauritsen, T. and McCoy, D. T. and Myhre, G. and M{\"u}lmenst{\"a}dt, J. and Neubauer, D. and Possner, A. and Rugenstein, M. and Sato, Y. and Schulz, M. and Schwartz, S. E. and Sourdeval, O. and Storelvmo, T. and Toll, V. and Winker, D. and Stevens, B.},
  year = 2020,
  journal = {Reviews of Geophysics},
  volume = {58},
  number = {1},
  pages = {e2019RG000660},
  issn = {1944-9208},
  doi = {10.1029/2019RG000660},
  copyright = {\copyright 2019. The Authors.},
  langid = {english}
}

@article{benderFactorsControllingCloud2016,
  title = {Factors {{Controlling Cloud Albedo}} in {{Marine Subtropical Stratocumulus Regions}} in {{Climate Models}} and {{Satellite Observations}}},
  author = {Bender, Frida A.-M. and Engstr{\"o}m, Anders and Karlsson, Johannes},
  year = 2016,
  month = may,
  journal = {Journal of Climate},
  volume = {29},
  number = {10},
  pages = {3559--3587},
  issn = {0894-8755, 1520-0442},
  doi = {10.1175/JCLI-D-15-0095.1},
  langid = {english}
}

@article{blosseyMarineLowCloud2013,
  title = {Marine Low Cloud Sensitivity to an Idealized Climate Change: {{The CGILS LES}} Intercomparison},
  shorttitle = {Marine Low Cloud Sensitivity to an Idealized Climate Change},
  author = {Blossey, Peter N. and Bretherton, Christopher S. and Zhang, Minghua and Cheng, Anning and Endo, Satoshi and Heus, Thijs and Liu, Yangang and Lock, Adrian P. and {de Roode}, Stephan R. and Xu, Kuan-Man},
  year = 2013,
  journal = {Journal of Advances in Modeling Earth Systems},
  volume = {5},
  number = {2},
  pages = {234--258},
  issn = {1942-2466},
  doi = {10.1002/jame.20025},
  copyright = {\copyright 2013. American Geophysical Union. All Rights Reserved.},
  langid = {english}
}

@article{ceppiEmergingLowcloudFeedback2026,
  title = {Emerging Low-Cloud Feedback and Adjustment in Global Satellite Observations},
  author = {Ceppi, Paulo and Wilson Kemsley, Sarah and Andersen, Hendrik and Andrews, Timothy and Kramer, Ryan J. and Nowack, Peer and Wall, Casey J. and Zelinka, Mark D.},
  year = 2026,
  month = mar,
  journal = {Atmospheric Chemistry and Physics},
  volume = {26},
  number = {6},
  pages = {4153--4171},
  issn = {1680-7324},
  doi = {10.5194/acp-26-4153-2026},
  copyright = {https://creativecommons.org/licenses/by/4.0/},
  langid = {english}
}

@article{christensenAerosolsEnhanceCloud2020,
  title = {Aerosols Enhance Cloud Lifetime and Brightness along the Stratus-to-Cumulus Transition},
  author = {Christensen, Matthew W. and Jones, William K. and Stier, Philip},
  year = 2020,
  month = jul,
  journal = {Proceedings of the National Academy of Sciences},
  volume = {117},
  number = {30},
  pages = {17591--17598},
  publisher = {Proceedings of the National Academy of Sciences},
  doi = {10.1073/pnas.1921231117}
}

@article{christensenOpportunisticExperimentsConstrain2022,
  title = {Opportunistic Experiments to Constrain Aerosol Effective Radiative Forcing},
  author = {Christensen, Matthew W. and Gettelman, Andrew and Cermak, Jan and Dagan, Guy and Diamond, Michael and Douglas, Alyson and Feingold, Graham and Glassmeier, Franziska and Goren, Tom and Grosvenor, Daniel P. and Gryspeerdt, Edward and Kahn, Ralph and Li, Zhanqing and Ma, Po-Lun and Malavelle, Florent and McCoy, Isabel L. and McCoy, Daniel T. and McFarquhar, Greg and M{\"u}lmenst{\"a}dt, Johannes and Pal, Sandip and Possner, Anna and Povey, Adam and Quaas, Johannes and Rosenfeld, Daniel and Schmidt, Anja and Schr{\"o}dner, Roland and Sorooshian, Armin and Stier, Philip and Toll, Velle and {Watson-Parris}, Duncan and Wood, Robert and Yang, Mingxi and Yuan, Tianle},
  year = 2022,
  month = jan,
  journal = {Atmospheric Chemistry and Physics},
  volume = {22},
  number = {1},
  pages = {641--674},
  publisher = {Copernicus GmbH},
  issn = {1680-7316},
  doi = {10.5194/acp-22-641-2022},
  langid = {english}
}

@misc{diamondDrizzleDrivesModel2026,
  title = {Drizzle Drives Model Differences in the {{Southeastern Atlantic Stratocumulus Transitions}} with {{Aerosol-Rain-Radiation}} Interactions ({{SEA STARR}}) Large Eddy Simulation Intercomparison Project},
  author = {Diamond, Michael S. and Ackerman, Andrew S. and Bar{\'o} P{\'e}rez, Alejandro and Fridlind, Ann M. and Erfani, Ehsan and Jungbacker, Caspar and Lee, Hyunho and Painemal, David and Bender, Frida A.-M. and Ekman, Annica M. L. and Glassmeier, Franziska and Feingold, Graham and Jansson, Fredrik and Johnson, David A. and Schwarz, Matthias and Wood, Robert and Yamaguchi, Takanobu and Zhang, Jianhao and Zhou, Xiaoli and Zuidema, Paquita},
  year = 2026,
  month = oct,
  publisher = {{Copernicus GmbH}},
  doi = {10.5194/egusphere-2026-5350},
  archiveprefix = {EGUsphere},
  copyright = {https://creativecommons.org/licenses/by/4.0/}
}

@article{donovanEarthCARELidarCloud2024,
  title = {The {{EarthCARE}} Lidar Cloud and Aerosol Profile Processor ({{A-PRO}}): The {{A-AER}}, {{A-EBD}}, {{A-TC}}, and {{A-ICE}} Products},
  shorttitle = {The {{EarthCARE}} Lidar Cloud and Aerosol Profile Processor ({{A-PRO}})},
  author = {Donovan, David Patrick and Van Zadelhoff, Gerd-Jan and Wang, Ping},
  year = 2024,
  month = sep,
  journal = {Atmospheric Measurement Techniques},
  volume = {17},
  number = {17},
  pages = {5301--5340},
  issn = {1867-8548},
  doi = {10.5194/amt-17-5301-2024},
  copyright = {https://creativecommons.org/licenses/by/4.0/},
  langid = {english}
}

@article{eastmanWindRainClosed2022,
  title = {Wind, {{Rain}}, and the {{Closed}} to {{Open Cell Transition}} in {{Subtropical Marine Stratocumulus}}},
  author = {Eastman, Ryan and McCoy, Isabel L. and Wood, Robert},
  year = 2022,
  journal = {Journal of Geophysical Research: Atmospheres},
  volume = {127},
  number = {20},
  pages = {e2022JD036795},
  issn = {2169-8996},
  doi = {10.1029/2022JD036795},
  copyright = {\copyright{} 2022. American Geophysical Union. All Rights Reserved.},
  langid = {english}
}

@article{erfaniSimulatingAerosolLifecycle2022,
  title = {Simulating {{Aerosol Lifecycle Impacts}} on the {{Subtropical Stratocumulus}}-to-{{Cumulus Transition Using Large-Eddy Simulations}}},
  author = {Erfani, Ehsan and Blossey, Peter and Wood, Robert and Mohrmann, Johannes and Doherty, Sarah J. and Wyant, Matthew and O, Kuan-Ting},
  year = 2022,
  journal = {Journal of Geophysical Research: Atmospheres},
  volume = {127},
  number = {21},
  pages = {e2022JD037258},
  issn = {2169-8996},
  doi = {10.1029/2022JD037258},
  copyright = {\copyright{} 2022. The Authors.},
  langid = {english}
}

@article{fast4modeModalAerosol2026a,
  title = {The 4-Mode {{Modal Aerosol Module}} in {{C}}++ ({{MAM4xx}}) v1.0: Representing Prognostic Aerosols in a Global Cloud-System Resolving Atmosphere Model for {{GPU}} Exascale Computing},
  shorttitle = {The 4-Mode {{Modal Aerosol Module}} in {{C}}+ + ({{MAM4xx}}) v1.0},
  author = {Fast, Jerome D. and Singh, Balwinder and {Diaz-Ibarra}, Oscar and Johnson, Jeff and Dhandapani, Chandru and Gaudet, Brian and Hassan, Taufiq and Huang, Meng and Litzinger, Jaelyn and Overfelt, James and Pressel, Kyle and Schmidt, Michael and Tang, Shuaiqi and Varble, Adam C. and Wan, Hui and Wu, Mingxuan and Zhang, Kai and Ma, Po-Lun},
  year = 2026,
  month = nov,
  journal = {Geoscientific Model Development},
  volume = {19},
  number = {22},
  pages = {11103--11123},
  issn = {1991-9603},
  doi = {10.5194/gmd-19-11103-2026},
  copyright = {https://creativecommons.org/licenses/by/4.0/},
  langid = {english}
}

@article{feingoldReversibilityTransitionsClosed2015b,
  title = {On the Reversibility of Transitions between Closed and Open Cellular Convection},
  author = {Feingold, G. and Koren, I. and Yamaguchi, T. and Kazil, J.},
  year = 2015,
  month = jul,
  journal = {Atmospheric Chemistry and Physics},
  volume = {15},
  number = {13},
  pages = {7351--7367},
  issn = {1680-7324},
  doi = {10.5194/acp-15-7351-2015},
  copyright = {https://creativecommons.org/licenses/by/3.0/},
  langid = {english}
}

@article{ferrareAirborneHSRL2Measurements2023,
  title = {Airborne {{HSRL-2}} Measurements of Elevated Aerosol Depolarization Associated with Non-Spherical Sea Salt},
  author = {Ferrare, Richard and Hair, Johnathan and Hostetler, Chris and Shingler, Taylor and Burton, Sharon P. and Fenn, Marta and Clayton, Marian and Scarino, Amy Jo and Harper, David and Seaman, Shane and Cook, Anthony and Crosbie, Ewan and Winstead, Edward and Ziemba, Luke and Thornhill, Lee and Robinson, Claire and Moore, Richard and Vaughan, Mark and Sorooshian, Armin and Schlosser, Joseph S. and Liu, Hongyu and Zhang, Bo and Diskin, Glenn and DiGangi, Josh and Nowak, John and Choi, Yonghoon and Zuidema, Paquita and Chellappan, Seethala},
  year = 2023,
  month = apr,
  journal = {Frontiers in Remote Sensing},
  volume = {4},
  pages = {1143944},
  issn = {2673-6187},
  doi = {10.3389/frsen.2023.1143944}
}

@article{fonsInvestigatingSignStratocumulus2024,
  title = {Investigating the Sign of Stratocumulus Adjustments to Aerosols in the {{ICON}} Global Storm-Resolving Model},
  author = {Fons, Emilie and Naumann, Ann Kristin and Neubauer, David and Lang, Theresa and Lohmann, Ulrike},
  year = 2024,
  month = aug,
  journal = {Atmospheric Chemistry and Physics},
  volume = {24},
  number = {15},
  pages = {8653--8675},
  issn = {1680-7324},
  doi = {10.5194/acp-24-8653-2024},
  copyright = {https://creativecommons.org/licenses/by/4.0/},
  langid = {english}
}

@article{frankeOneyearObservationsParticle2001,
  title = {One-year Observations of Particle Lidar Ratio over the Tropical {{Indian Ocean}} with {{Raman}} Lidar},
  author = {Franke, Kathleen and Ansmann, Albert and M{\"u}ller, Detlef and Althausen, Dietrich and Wagner, Frank and Scheele, Rinus},
  year = 2001,
  month = dec,
  journal = {Geophysical Research Letters},
  volume = {28},
  number = {24},
  pages = {4559--4562},
  issn = {0094-8276, 1944-8007},
  doi = {10.1029/2001GL013671},
  copyright = {http://onlinelibrary.wiley.com/termsAndConditions\#vor},
  langid = {english}
}

@article{glassmeierAerosolcloudclimateCoolingOverestimated2021,
  title = {Aerosol-Cloud-Climate Cooling Overestimated by Ship-Track Data},
  author = {Glassmeier, Franziska and Hoffmann, Fabian and Johnson, Jill S. and Yamaguchi, Takanobu and Carslaw, Ken S. and Feingold, Graham},
  year = 2021,
  month = jan,
  journal = {Science},
  volume = {371},
  number = {6528},
  pages = {485--489},
  publisher = {American Association for the Advancement of Science},
  doi = {10.1126/science.abd3980}
}

@article{glassmeierEmulatorApproachStratocumulus2019,
  title = {An Emulator Approach to Stratocumulus Susceptibility},
  author = {Glassmeier, F. and Hoffmann, F. and Johnson, J. S. and Yamaguchi, T. and Carslaw, K. S. and Feingold, G.},
  year = 2019,
  journal = {Atmospheric Chemistry and Physics},
  volume = {19},
  number = {15},
  pages = {10191--10203},
  doi = {10.5194/acp-19-10191-2019}
}

@article{glassmeierNetworkApproachPatterns2017,
  title = {Network Approach to Patterns in Stratocumulus Clouds},
  author = {Glassmeier, Franziska and Feingold, Graham},
  year = 2017,
  month = oct,
  journal = {Proceedings of the National Academy of Sciences},
  volume = {114},
  number = {40},
  pages = {10578--10583},
  publisher = {Proceedings of the National Academy of Sciences},
  doi = {10.1073/pnas.1706495114}
}

@article{gorenExtensiveClosedCell2015,
  title = {Extensive Closed Cell Marine Stratocumulus Downwind of {{Europe}}---{{A}} Large Aerosol Cloud Mediated Radiative Effect or Forcing?},
  author = {Goren, Tom and Rosenfeld, Daniel},
  year = 2015,
  journal = {Journal of Geophysical Research: Atmospheres},
  volume = {120},
  number = {12},
  pages = {6098--6116},
  issn = {2169-8996},
  doi = {10.1002/2015JD023176},
  copyright = {\copyright 2015. American Geophysical Union. All Rights Reserved.},
  langid = {english}
}

@article{gotoImpactsDoublemomentBulk2024,
  title = {Impacts of a Double-Moment Bulk Cloud Microphysics Scheme ({{NDW6-G23}}) on Aerosol Fields in {{NICAM}}.19 with a Global 14 Km Grid Resolution},
  author = {Goto, Daisuke and Seiki, Tatsuya and Suzuki, Kentaroh and Yashiro, Hisashi and Takemura, Toshihiko},
  year = 2024,
  month = jan,
  journal = {Geoscientific Model Development},
  volume = {17},
  number = {2},
  pages = {651--684},
  issn = {1991-9603},
  doi = {10.5194/gmd-17-651-2024},
  copyright = {https://creativecommons.org/licenses/by/4.0/},
  langid = {english}
}

@article{gryspeerdtConstrainingAerosolInfluence2016,
  title = {Constraining the Aerosol Influence on Cloud Fraction},
  author = {Gryspeerdt, E. and Quaas, J. and Bellouin, N.},
  year = 2016,
  journal = {Journal of Geophysical Research: Atmospheres},
  volume = {121},
  number = {7},
  pages = {3566--3583},
  issn = {2169-8996},
  doi = {10.1002/2015JD023744},
  copyright = {\copyright 2016. American Geophysical Union. All Rights Reserved.},
  langid = {english}
}

@article{gryspeerdtObservingShorttimescaleCloud2022,
  title = {Observing Short-Timescale Cloud Development to Constrain Aerosol--Cloud Interactions},
  author = {Gryspeerdt, Edward and Glassmeier, Franziska and Feingold, Graham and Hoffmann, Fabian and {Murray-Watson}, Rebecca J.},
  year = 2022,
  month = sep,
  journal = {Atmospheric Chemistry and Physics},
  volume = {22},
  number = {17},
  pages = {11727--11738},
  publisher = {Copernicus GmbH},
  issn = {1680-7316},
  doi = {10.5194/acp-22-11727-2022},
  langid = {english}
}

@article{hartleyPropertiesAerosolsAloft2000,
  title = {Properties of Aerosols Aloft Relevant to Direct Radiative Forcing off the mid-{{Atlantic}} Coast of the {{United States}}},
  author = {Hartley, W. Seth and Hobbs, Peter V. and Ross, John L. and Russell, Philip B. and Livingston, John M.},
  year = 2000,
  month = apr,
  journal = {Journal of Geophysical Research: Atmospheres},
  volume = {105},
  number = {D8},
  pages = {9859--9885},
  issn = {0148-0227},
  doi = {10.1029/1999JD900844},
  copyright = {http://onlinelibrary.wiley.com/termsAndConditions\#vor},
  langid = {english}
}

@misc{hernandezAerosolMemoryStratocumulus2026,
  title = {Aerosol Memory in Stratocumulus Clouds Leads to Noise-Induced Patterns and Non-Ergodic Sampling},
  author = {Hernandez, Benjamin and Glassmeier, Franziska},
  year = 2026,
  month = may,
  number = {arXiv:2605.04002},
  primaryclass = {physics.ao-ph},
  publisher = {arXiv},
  doi = {10.48550/arXiv.2605.04002},
  archiveprefix = {arXiv}
}

@article{hoffmannImpactAerosolCloud2024,
  title = {The Impact of Aerosol on Cloud Water: A Heuristic Perspective},
  shorttitle = {The Impact of Aerosol on Cloud Water},
  author = {Hoffmann, Fabian and Glassmeier, Franziska and Feingold, Graham},
  year = 2024,
  month = dec,
  journal = {Atmospheric Chemistry and Physics},
  volume = {24},
  number = {23},
  pages = {13403--13412},
  publisher = {Copernicus GmbH},
  issn = {1680-7316},
  doi = {10.5194/acp-24-13403-2024},
  langid = {english}
}

@article{holbenEmergingGroundbasedAerosol2001,
  title = {An Emerging Ground-based Aerosol Climatology: {{Aerosol}} Optical Depth from {{AERONET}}},
  shorttitle = {An Emerging Ground-based Aerosol Climatology},
  author = {Holben, B. N. and Tanr{\'e}, D. and Smirnov, A. and Eck, T. F. and Slutsker, I. and Abuhassan, N. and Newcomb, W. W. and Schafer, J. S. and Chatenet, B. and Lavenu, F. and Kaufman, Y. J. and Vande Castle, J. and Setzer, A. and Markham, B. and Clark, D. and Frouin, R. and Halthore, R. and Karneli, A. and O'Neill, N. T. and Pietras, C. and Pinker, R. T. and Voss, K. and Zibordi, G.},
  year = 2001,
  month = jun,
  journal = {Journal of Geophysical Research: Atmospheres},
  volume = {106},
  number = {D11},
  pages = {12067--12097},
  issn = {0148-0227},
  doi = {10.1029/2001JD900014},
  copyright = {http://onlinelibrary.wiley.com/termsAndConditions\#vor},
  langid = {english}
}

@article{huangEvaluationE3SMSimulated2025,
  title = {Evaluation of {{E3SM Simulated Aerosols}} and {{Aerosol-Cloud Interactions Across GCM}} and {{Convection-Permitting Scales}}},
  author = {Huang, Meng and Ma, Po-Lun and Varble, Adam C. and Fast, Jerome D. and Hassan, Taufiq and Li, Jianfeng and Qin, Yi and Tang, Shuaiqi and Ullrich, Paul A. and Yao, Yu},
  year = 2025,
  journal = {Journal of Advances in Modeling Earth Systems},
  volume = {17},
  number = {12},
  pages = {e2025MS005288},
  issn = {1942-2466},
  doi = {10.1029/2025MS005288},
  langid = {english}
}

@article{kazilMesoscaleOrganizationEntrainment2017,
  title = {Mesoscale Organization, Entrainment, and the Properties of a Closed-Cell Stratocumulus Cloud},
  author = {Kazil, J. and Yamaguchi, T. and Feingold, G.},
  year = 2017,
  journal = {Journal of Advances in Modeling Earth Systems},
  volume = {9},
  number = {5},
  pages = {2214--2229},
  issn = {1942-2466},
  doi = {10.1002/2017MS001072},
  copyright = {\copyright{} 2017. The Authors.},
  langid = {english}
}

@article{lecuyerReassessingEffectCloud2019,
  title = {Reassessing the {{Effect}} of {{Cloud Type}} on {{Earth}}'s {{Energy Balance}} in the {{Age}} of {{Active Spaceborne Observations}}. {{Part I}}: {{Top}} of {{Atmosphere}} and {{Surface}}},
  shorttitle = {Reassessing the {{Effect}} of {{Cloud Type}} on {{Earth}}'s {{Energy Balance}} in the {{Age}} of {{Active Spaceborne Observations}}. {{Part I}}},
  author = {L'Ecuyer, Tristan S. and Hang, Yun and Matus, Alexander V. and Wang, Zhien},
  year = 2019,
  month = oct,
  journal = {Journal of Climate},
  volume = {32},
  number = {19},
  pages = {6197--6217},
  publisher = {American Meteorological Society},
  issn = {0894-8755, 1520-0442},
  doi = {10.1175/JCLI-D-18-0753.1},
  chapter = {Journal of Climate},
  langid = {english}
}

@article{leeResolvingAwayStratocumulus2022,
  title = {Resolving {{Away Stratocumulus Biases}} in {{Modern Global Climate Models}}},
  author = {Lee, Hsiang-He and Bogenschutz, Peter and Yamaguchi, Takanobu},
  year = 2022,
  month = sep,
  journal = {Geophysical Research Letters},
  volume = {49},
  number = {18},
  pages = {e2022GL099422},
  issn = {0094-8276, 1944-8007},
  doi = {10.1029/2022GL099422},
  langid = {english}
}

@article{lyuDevelopmentUnitedStates2025,
  title = {Development of the {{United States GReenhouse Gas}} and {{Air Pollutants Emissions System}} ({{GRA{\textsuperscript{2}}PES}})},
  author = {Lyu, Congmeng and Harkins, Colin and Li, Meng and Mueller, Kimberly and Prothero, Jack and Verreyken, Bert and Miller, John B. and Lehman, Scott J. and Peischl, Jeff and Gilman, Jessica B. and Warneke, Carsten and Coggon, Matthew M. and Stockwell, Chelsea E. and Brown, Steven S. and Zuraski, Kristen and Lamplugh, Aaron and Gurney, Kevin R. and Gawuc, Lech and Dass, Pawlok and Hoesly, Rachel M. and Smith, Steven J. and Oda, Tomohiro and Hutyra, Lucy R. and Gately, Conor K. and Granier, Claire and Whetstone, James R. and McDonald, Brian C.},
  year = 2025,
  month = oct,
  journal = {Journal of Geophysical Research: Atmospheres},
  volume = {130},
  number = {20},
  pages = {e2025JD043597},
  issn = {2169-897X, 2169-8996},
  doi = {10.1029/2025JD043597},
  langid = {english}
}

@article{mahfouzPrescribingAerosolEffective2025,
  title = {Prescribing the Aerosol Effective Radiative Forcing in the {{Simple Cloud-Resolving E3SM Atmosphere Model}} V1},
  author = {Mahfouz, Naser and Beydoun, Hassan and M{\"u}lmenst{\"a}dt, Johannes and Keen, Noel and Varble, Adam C. and Bertagna, Luca and Bogenschutz, Peter and Bradley, Andrew and Christensen, Matthew W. and Clevenger, T. Conrad and Donahue, Aaron and Fast, Jerome and Foucar, James and Golaz, Jean-Christophe and Guba, Oksana and Hannah, Walter and Hillman, Benjamin and Jacob, Robert and Lin, Wuyin and Ma, Po-Lun and Qian, Yun and Singh, Balwinder and Terai, Christopher and Wang, Hailong and Wu, Mingxuan and Zhang, Kai and Gettelman, Andrew and Taylor, Mark and Leung, L. Ruby and Caldwell, Peter and Burrows, Susannah},
  year = 2025,
  month = nov,
  journal = {Atmospheric Chemistry and Physics},
  volume = {25},
  number = {21},
  pages = {15105--15120},
  issn = {1680-7324},
  doi = {10.5194/acp-25-15105-2025},
  copyright = {https://creativecommons.org/licenses/by/4.0/},
  langid = {english}
}

@article{matthiasVerticalAerosolDistribution2004,
  title = {Vertical Aerosol Distribution over {{Europe}}: {{Statistical}} Analysis of {{Raman}} Lidar Data from 10 {{European Aerosol Research Lidar Network}} ({{EARLINET}}) Stations},
  shorttitle = {Vertical Aerosol Distribution over {{Europe}}},
  author = {Matthias, V. and Balis, D. and B{\"o}senberg, J. and Eixmann, R. and Iarlori, M. and Komguem, L. and Mattis, I. and Papayannis, A. and Pappalardo, G. and Perrone, M. R. and Wang, X.},
  year = 2004,
  month = sep,
  journal = {Journal of Geophysical Research: Atmospheres},
  volume = {109},
  number = {D18},
  pages = {D18201},
  issn = {0148-0227},
  doi = {10.1029/2004JD004638},
  copyright = {http://onlinelibrary.wiley.com/termsAndConditions\#vor},
  langid = {english}
}

@article{mattisMultiyearAerosolObservations2004,
  title = {Multiyear Aerosol Observations with Dual-wavelength {{Raman}} Lidar in the Framework of {{EARLINET}}},
  author = {Mattis, Ina and Ansmann, Albert and M{\"u}ller, Detlef and Wandinger, Ulla and Althausen, Dietrich},
  year = 2004,
  month = jul,
  journal = {Journal of Geophysical Research: Atmospheres},
  volume = {109},
  number = {D13},
  pages = {D13203},
  issn = {0148-0227},
  doi = {10.1029/2004JD004600},
  copyright = {http://onlinelibrary.wiley.com/termsAndConditions\#vor},
  langid = {english}
}

@article{mayerEarthCARERevealsDetails2026,
  title = {{{EarthCARE}} Reveals Details on the Role of Rain in Closed-to-Open Cell Transitions},
  author = {Mayer, Johanna and Gasbarra, Daniele and Hogan, Robin J. and Malina, Edward and Mason, Shannon L. and Piskala Gvozdikova, Blanka},
  year = 2026,
  month = oct,
  journal = {Atmospheric Chemistry and Physics},
  volume = {26},
  number = {19},
  pages = {14085--14110},
  issn = {1680-7324},
  doi = {10.5194/acp-26-14085-2026},
  copyright = {https://creativecommons.org/licenses/by/4.0/},
  langid = {english}
}

@article{mohrmannIdentifyingMeteorologicalInfluences2021,
  title = {Identifying Meteorological Influences on Marine Low-Cloud Mesoscale Morphology Using Satellite Classifications},
  author = {Mohrmann, Johannes and Wood, Robert and Yuan, Tianle and Song, Hua and Eastman, Ryan and Oreopoulos, Lazaros},
  year = 2021,
  month = jun,
  journal = {Atmospheric Chemistry and Physics},
  volume = {21},
  number = {12},
  pages = {9629--9642},
  issn = {1680-7324},
  doi = {10.5194/acp-21-9629-2021},
  copyright = {https://creativecommons.org/licenses/by/4.0/},
  langid = {english}
}

@article{muhlbauerClimatologyStratocumulusCloud2014,
  title = {Climatology of Stratocumulus Cloud Morphologies: Microphysical Properties and Radiative Effects},
  shorttitle = {Climatology of Stratocumulus Cloud Morphologies},
  author = {Muhlbauer, A. and McCoy, I. L. and Wood, R.},
  year = 2014,
  month = jul,
  journal = {Atmospheric Chemistry and Physics},
  volume = {14},
  number = {13},
  pages = {6695--6716},
  issn = {1680-7324},
  doi = {10.5194/acp-14-6695-2014},
  copyright = {https://creativecommons.org/licenses/by/3.0/},
  langid = {english}
}

@article{mulmenstadtRadiativeForcingAerosol2018,
  title = {The {{Radiative Forcing}} of {{Aerosol}}--{{Cloud Interactions}} in {{Liquid Clouds}}: {{Wrestling}} and {{Embracing Uncertainty}}},
  shorttitle = {The {{Radiative Forcing}} of {{Aerosol}}--{{Cloud Interactions}} in {{Liquid Clouds}}},
  author = {M{\"u}lmenst{\"a}dt, Johannes and Feingold, Graham},
  year = 2018,
  month = mar,
  journal = {Current Climate Change Reports},
  volume = {4},
  number = {1},
  pages = {23--40},
  issn = {2198-6061},
  doi = {10.1007/s40641-018-0089-y},
  langid = {english}
}

@article{myersObservationalConstraintsLow2021,
  title = {Observational Constraints on Low Cloud Feedback Reduce Uncertainty of Climate Sensitivity},
  author = {Myers, Timothy A. and Scott, Ryan C. and Zelinka, Mark D. and Klein, Stephen A. and Norris, Joel R. and Caldwell, Peter M.},
  year = 2021,
  month = jun,
  journal = {Nature Climate Change},
  volume = {11},
  number = {6},
  pages = {501--507},
  issn = {1758-6798},
  doi = {10.1038/s41558-021-01039-0}
}

@article{nowakFirstLookGlobal2025,
  title = {A {{First Look}} at the {{Global Climatology}} of {{Low-Level Clouds}} in {{Storm Resolving Models}}},
  author = {Nowak, Jakub L. and Dragaud, Ian C. D. V. and Lee, Junhong and Dziekan, Piotr and Mellado, Juan Pedro and Stevens, Bjorn},
  year = 2025,
  journal = {Journal of Advances in Modeling Earth Systems},
  volume = {17},
  number = {3},
  pages = {e2024MS004340},
  issn = {1942-2466},
  doi = {10.1029/2024MS004340},
  copyright = {\copyright{} 2025 The Author(s). Journal of Advances in Modeling Earth Systems published by Wiley Periodicals LLC on behalf of American Geophysical Union.},
  langid = {english}
}

@article{parkNegligibleContributionAerosols2025,
  title = {Negligible Contribution from Aerosols to Recent Trends in {{Earth}}'s Energy Imbalance},
  author = {Park, Chanyoung and Soden, Brian J.},
  year = 2025,
  month = nov,
  journal = {Science Advances},
  volume = {11},
  number = {48},
  pages = {eadv9429},
  issn = {2375-2548},
  doi = {10.1126/sciadv.adv9429},
  langid = {english}
}

@article{prabhakaranAerosolCloudInteractions2026,
  title = {Aerosol--Cloud Interactions in Marine Low-Clouds in a Warmer Climate},
  author = {Prabhakaran, Prasanth and Myers, Timothy A. and Hoffmann, Fabian and Feingold, Graham},
  year = 2026,
  month = apr,
  journal = {Atmospheric Chemistry and Physics},
  volume = {26},
  number = {7},
  pages = {5151--5167},
  issn = {1680-7324},
  doi = {10.5194/acp-26-5151-2026},
  copyright = {https://creativecommons.org/licenses/by/4.0/},
  langid = {english}
}

@article{prabhakaranEffectsIntermittentAerosol2024,
  title = {Effects of Intermittent Aerosol Forcing on the Stratocumulus-to-Cumulus Transition},
  author = {Prabhakaran, Prasanth and Hoffmann, Fabian and Feingold, Graham},
  year = 2024,
  month = feb,
  journal = {Atmospheric Chemistry and Physics},
  volume = {24},
  number = {3},
  pages = {1919--1937},
  publisher = {Copernicus GmbH},
  issn = {1680-7316},
  doi = {10.5194/acp-24-1919-2024},
  langid = {english}
}

@article{quaasConstrainingTwomeyEffect2020,
  title = {Constraining the {{Twomey}} Effect from Satellite Observations: Issues and Perspectives},
  shorttitle = {Constraining the {{Twomey}} Effect from Satellite Observations},
  author = {Quaas, Johannes and Arola, Antti and Cairns, Brian and Christensen, Matthew and Deneke, Hartwig and Ekman, Annica M. L. and Feingold, Graham and Fridlind, Ann and Gryspeerdt, Edward and Hasekamp, Otto and Li, Zhanqing and Lipponen, Antti and Ma, Po-Lun and M{\"u}lmenst{\"a}dt, Johannes and Nenes, Athanasios and Penner, Joyce E. and Rosenfeld, Daniel and Schr{\"o}dner, Roland and Sinclair, Kenneth and Sourdeval, Odran and Stier, Philip and Tesche, Matthias and Van Diedenhoven, Bastiaan and Wendisch, Manfred},
  year = 2020,
  month = dec,
  journal = {Atmospheric Chemistry and Physics},
  volume = {20},
  number = {23},
  pages = {15079--15099},
  issn = {1680-7324},
  doi = {10.5194/acp-20-15079-2020},
  copyright = {https://creativecommons.org/licenses/by/4.0/},
  langid = {english}
}

@article{redemannClearcolumnClosureStudies2003,
  title = {Clear-column Closure Studies of Aerosols and Water Vapor Aboard the {{NCAR C}}-130 during {{ACE}}-{{Asia}}, 2001},
  author = {Redemann, J. and Masonis, S. J. and Schmid, B. and Anderson, T. L. and Russell, P. B. and Livingston, J. M. and Dubovik, O. and Clarke, A. D.},
  year = 2003,
  month = dec,
  journal = {Journal of Geophysical Research: Atmospheres},
  volume = {108},
  number = {D23},
  pages = {8655},
  issn = {0148-0227},
  doi = {10.1029/2003JD003442},
  copyright = {http://onlinelibrary.wiley.com/termsAndConditions\#vor},
  langid = {english}
}

@misc{roi-cohenSystematicObservationBasedEstimate2026,
  title = {Systematic {{Observation-Based Estimate}} of {{Effective Radiative Forcing}} from {{Aerosol}}--{{Cloud Interactions}}},
  author = {{Roi-Cohen}, Omer and Hadary, Gaea and Wall, Casey J. and Ceppi, Paulo and Dagan, Guy},
  year = 2026,
  month = jun,
  publisher = {{Copernicus GmbH}},
  doi = {10.5194/egusphere-2026-3075},
  archiveprefix = {EGUsphere},
  copyright = {https://creativecommons.org/licenses/by/4.0/}
}

@article{rosenfeldGlobalObservationsAerosolcloudprecipitationclimate2014,
  title = {Global Observations of Aerosol-Cloud-Precipitation-Climate Interactions},
  shorttitle = {Global Observations of Aerosol-Cloud-Precipitation-Climate Interactions},
  author = {Rosenfeld, Daniel and Andreae, Meinrat O. and Asmi, Ari and Chin, Mian and De Leeuw, Gerrit and Donovan, David P. and Kahn, Ralph and Kinne, Stefan and Kivek{\"a}s, Niku and Kulmala, Markku and Lau, William and Schmidt, K. Sebastian and Suni, Tanja and Wagner, Thomas and Wild, Martin and Quaas, Johannes},
  year = 2014,
  month = dec,
  journal = {Reviews of Geophysics},
  volume = {52},
  number = {4},
  pages = {750--808},
  issn = {87551209},
  doi = {10.1002/2013RG000441},
  copyright = {http://doi.wiley.com/10.1002/tdm\_license\_1.1},
  langid = {english}
}

@article{sansomStrongControlStratocumulustocumulus2026,
  title = {Strong Control of the Stratocumulus-to-Cumulus Transition Time by Aerosol: Analysis of the Joint Roles of Several Cloud-Controlling Factors Using {{Gaussian}} Process Emulation},
  shorttitle = {Strong Control of the Stratocumulus-to-Cumulus Transition Time by Aerosol},
  author = {Sansom, Rachel W. N. and Johnson, Jill S. and Regayre, Leighton A. and Lee, Lindsay A. and Carslaw, Ken S.},
  year = 2026,
  month = feb,
  journal = {Atmospheric Chemistry and Physics},
  volume = {26},
  number = {3},
  pages = {1713--1733},
  issn = {1680-7324},
  doi = {10.5194/acp-26-1713-2026},
  copyright = {https://creativecommons.org/licenses/by/4.0/},
  langid = {english}
}

@article{savic-jovcicStructureMesoscaleOrganization2008,
  title = {The {{Structure}} and {{Mesoscale Organization}} of {{Precipitating Stratocumulus}}},
  author = {{Savic-Jovcic}, Verica and Stevens, Bjorn},
  year = 2008,
  month = may,
  journal = {Journal of the Atmospheric Sciences},
  volume = {65},
  number = {5},
  pages = {1587--1605},
  publisher = {American Meteorological Society},
  issn = {0022-4928, 1520-0469},
  doi = {10.1175/2007JAS2456.1},
  chapter = {Journal of the Atmospheric Sciences},
  langid = {english}
}

@article{schmidColumnClosureStudies2003,
  title = {Column Closure Studies of Lower Tropospheric Aerosol and Water Vapor during {{ACE}}-{{Asia}} Using Airborne {{Sun}} Photometer and Airborne in Situ and Ship-based Lidar Measurements},
  author = {Schmid, B. and Hegg, D. A. and Wang, J. and Bates, D. and Redemann, J. and Russell, P. B. and Livingston, J. M. and Jonsson, H. H. and Welton, E. J. and Seinfeld, J. H. and Flagan, R. C. and Covert, D. S. and Dubovik, O. and Jefferson, A.},
  year = 2003,
  month = dec,
  journal = {Journal of Geophysical Research: Atmospheres},
  volume = {108},
  number = {D23},
  pages = {8656},
  issn = {0148-0227},
  doi = {10.1029/2002JD003361},
  copyright = {http://onlinelibrary.wiley.com/termsAndConditions\#vor},
  langid = {english}
}

@article{sharonAerosolCloudMicrophysical2006,
  title = {Aerosol and {{Cloud Microphysical Characteristics}} of {{Rifts}} and {{Gradients}} in {{Maritime Stratocumulus Clouds}}},
  author = {Sharon, Tarah M. and Albrecht, Bruce A. and Jonsson, Haflidi H. and Minnis, Patrick and Khaiyer, Mandana M. and Van Reken, Timothy M. and Seinfeld, John and Flagan, Rick},
  year = 2006,
  month = mar,
  journal = {Journal of the Atmospheric Sciences},
  volume = {63},
  number = {3},
  pages = {983--997},
  issn = {1520-0469, 0022-4928},
  doi = {10.1175/JAS3667.1},
  langid = {english}
}

@techreport{stevensEarthsNetIncoming2026,
  title = {Earth's Net Incoming Energy-Flux Imbalance (and Its Implications for Understanding Climate Change)},
  author = {Stevens, Bjorn and Andrews, Tim and Bender, Frida A.-M. and Bony, Sandrine and Ceppi, Paulo and Glassmeier, Franziska and Gl{\"o}ckner, Helene Marie and Gregory, Jonathan and Loeb, Norman G. and Masunaga, Hirohiko and Meyssignac, Benoit and Myhre, Gunnar and Rugenstein, Maria and Singer, Clare E. and Soden, Brian and Aubel, Alexis and Bellon, Gilles and Bolot, Maximilien and Clerbaux, Nicolas and Fi{\'e}vet, Romain and Fons, Emilie and Giorgetta, Marco A. and Hadas, Or and Hohenegger, Cathy and Kluft, Lukas and Krueger, Konstantin and L{\'e}cuyer, Jo and Mauritsen, Thorsten and Mayer, Bernhard and Mayer, Johanna and Mayer, Michael and McKim, Brett and Michibata, Takuro and {Orlijan-Rhyne}, Rowan and Park, Chanyoung and Roh, Woosub and Samset, Bj{\o}rn H. and Satoh, Masaki and Schmidt, Gavin A. and Schulz, Marius and Smith, Chris and Tselioudis, George and Tsushima, Yoko and Volkmer, Lea and Wilcox, Laura J.},
  year = 2026,
  type = {Reports on Earth System Science},
  number = {301},
  institution = {MPI f\"ur Meteorologie},
  doi = {10.17617/2.3711842},
  langid = {english}
}

@article{stevensEvaluationLargeEddySimulations2005,
  title = {Evaluation of {{Large-Eddy Simulations}} via {{Observations}} of {{Nocturnal Marine Stratocumulus}}},
  author = {Stevens, Bjorn and Moeng, Chin-Hoh and Ackerman, Andrew S. and Bretherton, Christopher S. and Chlond, Andreas and de Roode, Stephan and Edwards, James and Golaz, Jean-Christophe and Jiang, Hongli and Khairoutdinov, Marat and Kirkpatrick, Michael P. and Lewellen, David C. and Lock, Adrian and M{\"u}ller, Frank and Stevens, David E. and Whelan, Eoin and Zhu, Ping},
  year = 2005,
  month = jun,
  journal = {Monthly Weather Review},
  volume = {133},
  number = {6},
  pages = {1443--1462},
  publisher = {American Meteorological Society},
  issn = {1520-0493, 0027-0644},
  doi = {10.1175/MWR2930.1},
  chapter = {Monthly Weather Review},
  langid = {english}
}

@article{stevensUntanglingAerosolEffects2009,
  title = {Untangling Aerosol Effects on Clouds and Precipitation in a Buffered System},
  author = {Stevens, Bjorn and Feingold, Graham},
  year = 2009,
  month = oct,
  journal = {Nature},
  volume = {461},
  number = {7264},
  pages = {607--613},
  publisher = {Nature Publishing Group},
  issn = {1476-4687},
  doi = {10.1038/nature08281},
  copyright = {2009 Macmillan Publishers Limited. All rights reserved},
  langid = {english}
}

@article{suzukiGlobalCloudsystemresolvingSimulation2008,
  title = {Global Cloud-system-resolving Simulation of Aerosol Effect on Warm Clouds},
  author = {Suzuki, Kentaroh and Nakajima, Teruyuki and Satoh, Masaki and Tomita, Hirofumi and Takemura, Toshihiko and Nakajima, Takashi Y. and Stephens, Graeme L.},
  year = 2008,
  month = oct,
  journal = {Geophysical Research Letters},
  volume = {35},
  number = {19},
  pages = {L19817},
  issn = {0094-8276, 1944-8007},
  doi = {10.1029/2008GL035449},
  copyright = {http://onlinelibrary.wiley.com/termsAndConditions\#vor},
  langid = {english}
}

@article{tippettWeakLiquidWater2024,
  title = {Weak Liquid Water Path Response in Ship Tracks},
  author = {Tippett, Anna and Gryspeerdt, Edward and Manshausen, Peter and Stier, Philip and Smith, Tristan W. P.},
  year = 2024,
  month = dec,
  journal = {Atmospheric Chemistry and Physics},
  volume = {24},
  number = {23},
  pages = {13269--13283},
  publisher = {Copernicus GmbH},
  issn = {1680-7316},
  doi = {10.5194/acp-24-13269-2024},
  langid = {english}
}
\end{document}